\documentclass[11pt]{article}
\pdfoutput=1
\usepackage{jheppub}
\usepackage[usenames,dvipsnames,table]{xcolor}
\usepackage{graphicx,amsmath,amssymb,amsthm,multirow,array,bm,bbm,esint}
\usepackage[mathscr]{eucal}
\usepackage[bbgreekl]{mathbbol}
\usepackage{epsf,amsfonts}
\usepackage{slashed}
\usepackage[numbers,sort&compress]{natbib}
\usepackage{minibox}
\usepackage{pdflscape}
\usepackage{subcaption}
\usepackage{comment}
\usepackage{amsmath}
\usepackage{amsfonts}
\usepackage{tikz}
\usetikzlibrary{arrows.meta, bending, calc, decorations.pathreplacing}
\usepackage{tcolorbox}
\usepackage{algorithm}
\usepackage{algpseudocode}

\DeclareSymbolFontAlphabet{\mathbbm}{bbold}
\DeclareSymbolFontAlphabet{\mathbb}{AMSb}%

\makeatletter
\def\@fpheader{\phantom{Prepared for submission to JHEP}}
\makeatother

\usepackage{slashed}

\def\+{{+\!\!\!+}}		

\def \cT{\mathcal{T}}

\newcommand{\ttb}{$T\bar{T}$ }

\newif\ifboard \boardtrue

\title{$T\bar{T}$ deformation of symplectic fermion}

\author[\,a]{Kyung-Sun Lee,}
\author[\,b,c]{Himanshu Parihar,}
\author[\,b,c,d]{Junggi Yoon}
\affiliation[\,a]{School of Physics, Korea Institute for Advanced Study, 85 Hoegiro, Dongdaemun-gu, Seoul 02455, Republic of Korea}
\affiliation[\,b]{Department of Physics, College of Science, Kyung Hee University, 26 Kyunghee-daero, Dongdaemun-gu, Seoul 02447, Republic of Korea}
\affiliation[\,c]{Research Institute for Basic Sciences, Kyung Hee University, 26, Kyunghee-daero, Dongdaemun-gu, Seoul 02447, Republic of Korea}
\affiliation[\,d]{International Research Institute for Quantum Materials, Kyung Hee University, 26, Kyunghee-daero, Dongdaemun-gu, Seoul 02447, Republic of Korea}
\emailAdd{kyungsun.cogito.lee@gmail.com}
\emailAdd{himansp@khu.ac.kr}
\emailAdd{junggi.yoon@khu.ac.kr}

\abstract{The $T\bar T$ deformation is well understood for unitary seed theories. We study it
for the two-dimensional free symplectic fermion, a conformal field theory with $c=-2$ that is
unitary only with respect to the $\mathcal J$-inner product. The deforming operator is the top
form in the four Grassmann derivatives. As a result the deformed action solves the $T\bar T$
flow equation exactly and the deformed Hamiltonian truncates at quartic order. The canonical
map to the energy frame is an ordinary unitary conjugation but not a $\mathcal J$-unitary one.
The deformed Hamiltonian is therefore Hermitian with respect to a deformed metric
$\mathcal J_\lambda$ in the local frame, and its spectrum follows the universal $T\bar T$
formula with the effective central charge $c_{\rm eff}=1$. We compute three $c$-functions. The
finite-size scaling function is exact in the coupling. Zamolodchikov's $c$-function, computed
to third order, depends on the seed only through $c^2$ and acquires a logarithm at third order,
which we check against the known four-point function. The hashed $c$-function of the
$c_{\rm eff}$-theorem has the fixed-point value $0$ rather than $c_{\rm eff}$, because the
$\mathcal J$-even part of the stress tensor is non-local. Finally, the
$sl(2,\mathbb R)$-invariant $\alpha$-vacua survive the deformation kinematically but not
dynamically. They are no longer closed under time evolution, their energy departs from the
universal flow by a specific-heat term, the non-chiral ones are unstable for one sign of the
coupling, and their local correlators are corrected at first order by a conformal
reparametrization fixed by the pair correlations of the opposite chirality.
}

\begin{document}

\maketitle

\newpage

\section{Introduction}
\label{sec:intro}

The $T\bar T$ deformation of two-dimensional quantum field theories
\cite{Zamolodchikov:2004ce,Smirnov:2016lqw,Cavaglia:2016oda} is irrelevant and
yet solvable. The composite operator $T\bar T$ is well defined in any theory
with a local stress tensor. The deformed energies on a circle follow from the
undeformed ones through an inviscid Burgers equation. The deformation
preserves integrability, and in holographic settings it has been related to
gravity with a finite radial cutoff
\cite{McGough:2016lol,Kraus:2018xrn,Guica:2019nzm}. At the same time the
deformed theories are not local in the usual sense. They have no ultraviolet
fixed point, their correlators develop logarithms that signal non-locality
\cite{Cardy:2019qao,Hirano:2020ppu}, and depending on the sign of the coupling
either the density of states shows Hagedorn growth or the energies of highly
excited states become complex
\cite{Dubovsky:2012wk,Dubovsky:2017cnj,Giveon:2017nie,Bonelli:2018kik}. A
review is \cite{Jiang:2019epa}.

For bosonic seeds this structure is well understood. With fermions the
quantization is more delicate, because the canonical Dirac-bracket structure
itself can deform. A first-principles oscillator treatment of the free fermion
was carried to the first nontrivial order in $\lambda$ in \cite{Lee:2021iut},
and supersymmetric flows were studied in \cite{Chang:2018dge,Lee:2023uxj}. All
of these seeds are unitary. Here we deform a seed that is not unitary in the
conventional sense and ask which properties of the deformation survive, which
change, and what happens to the structure that makes the seed consistent.

The seed we choose is the free symplectic fermion
\cite{Gurarie:1993xq,Kausch:1995py,Kausch:2000fu}, a pair of anticommuting scalars with
central charge $c=-2$. It is the simplest conformal field theory with
negative central charge and, in the periodic sector, the simplest
logarithmic conformal field theory \cite{Gaberdiel:1998ps}. Its negative
central charge seems to force negative-norm states. As emphasized
in \cite{LeClair:2007iy,Robinson:2009xm} and made precise in \cite{Ryu:2022ffg}, these
negative norms are an artefact of the naive inner product: the path
integral defines an inner product twisted by the operator
$\mathcal J=(-1)^{N_c}$ counting the ghost-like excitations, with respect
to which all states have positive norm and the Hamiltonian is Hermitian.
With respect to the $\mathcal J$-inner product the adjoint of the Virasoro generator $L_n$ is no longer $L_{-n}$, and this evades the usual argument that a negative central charge forces negative-norm states.
The authors \cite{Ryu:2022ffg} also constructed a family of $sl(2,\mathbb R)$-invariant
$\alpha$-vacua in which the Hamiltonian is seemingly non-Hermitian and
yet has a real spectrum, in close analogy with the $\alpha$-vacua of de
Sitter space. The model therefore tests a question raised in a
different context \cite{Castro-Alvaredo:2017udm}, namely what a $c$-theorem
and unitarity mean when the inner product is not the naive one. The $T\bar T$
deformation is itself a similarity transformation that is not
$\mathcal J$-unitary, so it probes this question in a controlled way.

Our starting point is the Hamiltonian treatment of $T\bar T$-deformed
fermionic theories of \cite{Lee:2021iut} where the deformed theory is
mapped by a canonical transformation to a theory with the free oscillator
algebra and a Hamiltonian which is the universal function of the free
chiral energies. For the symplectic fermion this program closes in a
simple form. The deforming operator
$\dot{\bar\psi}\dot\psi\,\bar\psi'\psi'$ is the top form in the four
Grassmann derivatives, so the deformed action is the exact solution of
the flow equation with no resummation, the Hamiltonian truncates at
quartic order and the brackets are undeformed. The entire flow is
carried by the single operator $\sum_pL_p\bar L_p$ built from the two
Virasoro algebras of the seed. The canonical map that removes the
non-zero-mode tail of this operator is an ordinary unitary conjugation
which is not $\mathcal J$-unitary. As a consequence the deformed
Hamiltonian is Hermitian with respect to a deformed metric
$\mathcal J_\lambda$ in the local frame, and local operators are
$\mathcal J_\lambda$- rather than $\mathcal J$-Hermitian. This fact runs
through the rest of the paper.

With the deformed theory in hand we address two sets of questions. The
first concerns $c$-functions. For a $T\bar T$ deformation there are
several natural scaling functions: the finite-size function defined by
the Casimir energy, Zamolodchikov's function built from the stress-tensor
two-point functions \cite{Zamolodchikov:1986gt} and for a non-unitary
seed, the ``hashed'' function of \cite{Castro-Alvaredo:2017udm} which is built from the Hermitian parts of the
stress tensor with respect to the correct inner product. We compute all
three. The Casimir function is exact in the coupling and sits at
$c_{\rm eff}=1$ in the infrared. Zamolodchikov's function is universal at
second order, depending on the seed only through $c^2$ and at third
order acquires a logarithm which we check against the first-order
four-point function of \cite{Hirano:2020ppu}. It sits at $c=-2$ in the
infrared. The hashed function is non-negative and monotonic but, we
show, has fixed-point value $0$ rather than $c_{\rm eff}$: the step in
\cite{Castro-Alvaredo:2017udm} that identifies the two assumes that the
short-distance singularity of the hashed stress tensor is the
zero-temperature one, and this fails because the $\mathcal J$-even part
of the stress tensor is non-local. The symplectic fermion is thus an
explicit example in which the integrated thermal identity of the
$c_{\rm eff}$-theorem holds while its local consequence does not.

The second set of questions concerns the $\alpha$-vacua. We define the
deformed $\alpha$-vacua as Bogoliubov rotations of the dressed
oscillators and show that every kinematic property found in
\cite{Ryu:2022ffg} survives including an exact global $sl(2,\mathbb R)$
which we identify with the $Sp(2)$ symmetry of the symplectic-fermion
action and which commutes with the full Virasoro algebra. What the
deformation changes is dynamical. The $\alpha$-vacua are superpositions
over energy levels, and the deformed energies are not additive over modes.
The states are therefore no longer closed under time evolution. Their energy
departs from the universal flow at second order by a term proportional
to the specific heat of the seed, and the non-chiral ones are unstable for
negative coupling. Their local correlators are corrected at first
order by a conformal reparametrization of the holomorphic sector whose
profile is set by the pair correlations of the antiholomorphic
$\alpha$-vacuum. This is the state-dependent dynamical coordinate
transformation of \cite{Conti:2018tca,Cardy:2019qao,Hirano:2020ppu} with
the stress tensor replaced by its expectation value. We also
find that the pair correlations of the $\alpha$-vacuum in the
$\mathcal J$-norm do not vanish which corrects the two-point function
given in \cite{Ryu:2022ffg} for non-constant $\alpha_n$. For constant
$\alpha$ the pair terms cancel and the absence of the antipodal singularity
found there is unaffected.

The rest of the paper is organized as follows. In Section~\ref{sec:review} we review the
symplectic fermion and the $\mathcal J$-inner product.
In Section~\ref{sec:sf} we discuss the $T\bar T$ deformation: the exact flow at
the Lagrangian level, the Hamiltonian analysis, the canonical map and the spectrum. In Section~\ref{sec:cfunction} we analyze the various $c$-functions and discuss their implications for the $c_{\rm eff}$-theorem. Section \ref{sec:alpha} explores the properties of the $\alpha$-vacua in the deformed theory.
Section~\ref{sec:summary} summarizes the results and discusses open questions.

\section{The symplectic fermion and the $\mathcal J$-inner product}
\label{sec:review}

The free symplectic fermion is defined by the action
\begin{equation}
  S=\int d^2x\;\partial_\mu\bar\psi\,\partial^\mu\psi ,
  \label{eq:SFaction}
\end{equation}
where $\psi$ and $\bar\psi$ are anticommuting scalar fields
\cite{Kausch:1995py,Kausch:2000fu}. We place the theory on a circle of
circumference $L$ with anti-periodic boundary conditions,
$\psi(\sigma+L)=-\psi(\sigma)$, $\bar\psi(\sigma+L)=-\bar\psi(\sigma)$
so that all modes are half-integer. The canonical momenta are obtained
with right derivatives on $\psi$ and left derivatives on $\bar\psi$, as
in \eqref{eq:momenta} below. This choice is consistent with the
Hermitian adjoint, and the resulting anticommutation relations are
\eqref{eq:ccr}. On the Euclidean plane,
$z=e^{2\pi(\tau-i\sigma)/L}$, the fields have the mode expansion
\begin{equation}
  \begin{aligned}
  \psi&=\frac{i}{\sqrt{4\pi}}\sum_{n>0}\frac1n\Big(b_nz^{-n}-c_{-n}z^{n}
  +\bar b_n\bar z^{-n}-\bar c_{-n}\bar z^{n}\Big),\\
  \bar\psi&=\frac{i}{\sqrt{4\pi}}\sum_{n>0}\frac1n\Big(-b_{-n}z^{n}+c_nz^{-n}
  -\bar b_{-n}\bar z^{n}+\bar c_n\bar z^{-n}\Big),
  \end{aligned}
  \label{eq:SFmodes}
\end{equation}
with $n\in\mathbb N+\tfrac12$, and the oscillators obey
\begin{equation}
  \{b_n,b_m\}=|n|\,\delta_{n+m,0},\qquad
  \{c_n,c_m\}=-|n|\,\delta_{n+m,0},
  \label{eq:SFalgebra}
\end{equation}
and likewise for the barred modes, all other anticommutators vanishing.
The negative modes create and the positive modes annihilate. The sign
in the second relation of \eqref{eq:SFalgebra} is the characteristic
feature of the model: with the naive Hermitian adjoint,
$b_n^\dagger=b_{-n}$, $c_n^\dagger=c_{-n}$, the state $c_{-n}|0\rangle$
has norm
\begin{equation}
  \langle0|c_nc_{-n}|0\rangle=-n\,\langle0|0\rangle ,
\end{equation}
so the Fock space carries an indefinite inner product. In the
Hamiltonian
\begin{equation}
  H=\frac{2\pi}{L}\sum_{n>0}\Big(b_{-n}b_n+\bar b_{-n}\bar b_n
  -c_{-n}c_n-\bar c_{-n}\bar c_n\Big)+E_{\rm vac},
  \label{eq:SFham}
\end{equation}
the $c$-oscillators carry positive energy although their norm is negative. Unlike the
bosonic higher-derivative theories, this cannot be cured by exchanging
creation and annihilation operators.

The resolution of \cite{Ryu:2022ffg} is to change the
inner product. Let
\begin{equation}
  \mathcal J=\exp\Big[\pi i\sum_{n>0}\frac1n\big(c_{-n}c_n+\bar c_{-n}\bar c_n\big)\Big]
  =(-1)^{N_c+N_{\bar c}},
  \qquad \mathcal J^\dagger=\mathcal J,\quad \mathcal J^2=1 ,
  \label{eq:Joperator}
\end{equation}
which commutes with the oscillators $b_n,\bar b_n$ and anticommutes with
$c_n,\bar c_n$. The $\mathcal J$-inner product and the associated adjoint
are
\begin{equation}
  \langle\Phi|\Psi\rangle_{\mathcal J}\equiv\langle\Phi|\mathcal J|\Psi\rangle,
  \qquad
  \mathcal O^{\dagger_{\mathcal J}}\equiv\mathcal J\,\mathcal O^\dagger\,\mathcal J ,
  \label{eq:Jnorm}
\end{equation}
and in this inner product every Fock state has positive norm,
$\langle0|c_n\mathcal Jc_{-n}|0\rangle=+n\langle0|0\rangle$. Following
\cite{Ryu:2022ffg} we use a double-bracket notation in which kets are
the ordinary kets and bras are the $\mathcal J$-adjoints,
\begin{equation}
  |\Phi\rangle\!\rangle\equiv\Phi|0\rangle,\qquad
  \langle\!\langle\Phi|\equiv\langle0|\Phi^{\dagger_{\mathcal J}},\qquad
  \langle\!\langle\Phi|\mathcal O|\Psi\rangle\!\rangle
  =\langle\Phi|\mathcal O|\Psi\rangle_{\mathcal J} ,
  \label{eq:doublebracket}
\end{equation}
so that the double-bracket basis is the biorthogonal basis of the theory.
This is not an ad hoc prescription: it was shown in
\cite{Lee:2021iut,Ryu:2022ffg} that the path integral of the symplectic
fermion is the trace over the double-bracket states i.e. the ordinary
trace with $\mathcal J$ inserted, so that the $\mathcal J$-norm is the one
dictated by the path integral. The Hamiltonian \eqref{eq:SFham} is both
Hermitian and $\mathcal J$-Hermitian and the theory is unitary in the
$\mathcal J$-Hilbert space.

The stress tensor is $T(z)=-4\pi:\partial\bar\psi\partial\psi:$
and from the two-point function
\begin{equation}
  \langle\!\langle\partial\bar\psi(z)\partial\psi(w)\rangle\!\rangle
  =\frac{1}{8\pi}\,\frac{\sqrt{w/z}+\sqrt{z/w}}{(z-w)^2},
  \label{eq:SFprop}
\end{equation}
one finds the Virasoro algebra with
\begin{equation}
  c=-2,\qquad
  L_0=\sum_{m>0}\big(b_{-m}b_m-c_{-m}c_m\big)-\frac18,
  \label{eq:SFL0}
\end{equation}
the constant being fixed by point-splitting. The anti-periodic ground
state is thus not the $SL(2)$-invariant vacuum but the twist state of
weight $h=\bar h=-\tfrac18$, and the quantities that count degrees of
freedom, the Casimir energy and the entanglement entropy, are governed by
the effective central charge \cite{Itzykson:1986pk,Ryu:2022ffg}
\begin{equation}
  c_{\rm eff}=c-24h=1,\qquad
  E_{\rm vac}=-\frac{\pi c_{\rm eff}}{6L},\qquad
  S_{EE}(a)=\frac{c_{\rm eff}}{3}\log\frac{a}{\epsilon} .
  \label{eq:ceff}
\end{equation}
The standard argument that $c<0$ forces negative norms considers
$\|L_{-n}|h\rangle\|^2=\langle h|L_nL_{-n}|h\rangle$ and uses
$L_n^\dagger=L_{-n}$. In the $\mathcal J$-inner product the relevant
quantity is instead
\begin{equation}
  \langle\!\langle L_{-n}h|L_{-n}h\rangle\!\rangle
  =\langle h|\mathcal JL_n\mathcal J\,L_{-n}|h\rangle ,
  \qquad L_n^{\dagger_{\mathcal J}}=\mathcal JL_{-n}\mathcal J\neq L_{-n}
  \quad(n\neq0),
  \label{eq:loophole}
\end{equation}
because $L_{n\neq0}$ contains terms with an odd number of
$c$-oscillators. The Virasoro algebra alone therefore says nothing about
the sign, and the states $L_{-n}|0\rangle$ have positive
$\mathcal J$-norm. Only $L_0$ and $\bar L_0$ are $\mathcal J$-Hermitian,
and this is all that unitarity of the free dynamics requires. The
decomposition of the stress tensor into its $\mathcal J$-even and
$\mathcal J$-odd parts will play a central role in
Section~\ref{sec:cfunction}. The $\alpha$-vacua of \cite{Ryu:2022ffg},
which exploit the freedom of choosing a different Bogoliubov frame with
its own $\mathcal J$, are reviewed in Section~\ref{sec:alpha}.

\section{\ttb deformation of the symplectic fermion}
\label{sec:sf}

A single quartic term defines the deformed theory. We first show at the
level of the Lagrangian that this term solves the $T\bar T$ flow exactly and
derive the Burgers equation for the spectrum. The Hamiltonian analysis in
modes then constructs the canonical map to the energy frame and recovers the
same spectrum from the operator side. The \ttb-deformed action is
\begin{align}\label{eq:action}
    S = \int dt d\sigma (-\dot{\bar{\psi}}\dot{\psi}+\bar{\psi}'\psi'+\lambda \dot{\bar{\psi}}\dot{\psi}\bar{\psi}'\psi').
\end{align}
The conjugate momenta are then given by
\begin{alignat}{4}
    &\pi\,=\, {\overset{\leftarrow}{\delta} L\over \delta\dot{\psi}} = -\dot{\bar{\psi}}(1-\lambda\bar{\psi}'\psi') \implies \dot{\bar{\psi}} = -\pi(1+\lambda\bar{\psi}'\psi')\label{eq:momenta}\\
    &\bar{\pi}\,=\, {\overset{\rightarrow}{\delta} L\over \delta (\dot{\bar{\psi}}\,)} = -(1-\lambda\bar{\psi}'\psi')\dot{\psi} \implies \dot{\psi} = -\bar{\pi}(1+\lambda\bar{\psi}'\psi'),
\end{alignat}
and the canonical anticommutation relations are
\begin{align}
    &\{\pi(t, \sigma), \psi(t, \sigma')\} = i\delta(\sigma-\sigma'), \quad \{\bar{\pi}(t, \sigma), \bar{\psi}(t, \sigma')\} = -i\delta(\sigma-\sigma').
    \label{eq:ccr}
\end{align}
Since the kinetic term of \eqref{eq:action} is first order in each
time derivative, there are no second-class constraints. The momenta $\pi,\bar\pi$ are
independent variables, and the graded brackets \eqref{eq:ccr} are
undeformed. This is the structural difference from the Majorana case of
\cite{Lee:2021iut}, where the Dirac bracket itself deforms.

\subsection{Exact \ttb flow}
\label{sec:flow}

Let us write $\mathcal L=\mathcal L_0+\lambda\mathcal L_1$ with
$\mathcal L_0=-\dot{\bar\psi}\dot\psi+\bar\psi'\psi'$ and
$\mathcal L_1=\dot{\bar\psi}\dot\psi\,\bar\psi'\psi'$, and abbreviate
\begin{equation}
  k\equiv\dot{\bar\psi}\dot\psi,\qquad a\equiv\bar\psi'\psi',\qquad
  \mathcal P\equiv\dot{\bar\psi}\psi'+\bar\psi'\dot\psi ,
  \qquad\text{so that}\qquad \mathcal L_1=ka=ak .
\end{equation}
Since there are only four independent Grassmann derivatives
$\dot\psi,\dot{\bar\psi},\psi',\bar\psi'$, $\mathcal L_1$ is the top
form where every product of $\mathcal L_1$ with any of the four derivatives
vanishes and $k^2=a^2=0$. Two identities used repeatedly are
\begin{equation}
  (k+a)^2=2\mathcal L_1,\qquad \mathcal P^2=-2\mathcal L_1 .
  \label{eq:nilp}
\end{equation}
The second follows from $\dot{\bar\psi}\psi'\bar\psi'\dot\psi=-\mathcal L_1$, obtained by
moving $\dot\psi$ two places to the left, and from
$\bar\psi'\dot\psi\dot{\bar\psi}\psi'=(\dot\psi\dot{\bar\psi})(\bar\psi'\psi')=-\mathcal L_1$.

\subsubsection*{Canonical stress tensor}
With right derivatives on $\psi$ and left derivatives on $\bar\psi$, as in
\eqref{eq:momenta}, the canonical tensor is given by
\begin{equation}
  T^\mu{}_\nu=\partial_\nu\bar\psi\,
  \frac{\overset{\rightarrow}{\partial}\mathcal L}{\partial(\partial_\mu\bar\psi)}
  +\frac{\overset{\leftarrow}{\partial}\mathcal L}{\partial(\partial_\mu\psi)}\,
  \partial_\nu\psi-\delta^\mu_\nu\mathcal L .
\end{equation}
The four derivatives are $\pi=-\dot{\bar\psi}(1-\lambda a)$,
$\bar\pi=-(1-\lambda a)\dot\psi$,
$\overset{\leftarrow}{\partial}\mathcal L/\partial\psi'=(1+\lambda k)\bar\psi'$ and
$\overset{\rightarrow}{\partial}\mathcal L/\partial\bar\psi'=\psi'(1+\lambda k)$.
Inserting them and using nilpotency gives
\begin{equation}
  \begin{aligned}
  T^t{}_t&=\pi\dot\psi+\dot{\bar\psi}\bar\pi-\mathcal L
         =-k-a+\lambda\mathcal L_1=\mathcal H, \\
  T^\sigma{}_\sigma&=\bar\psi'\psi'(1+\lambda k)+(1+\lambda k)\bar\psi'\psi'-\mathcal L
         =k+a+\lambda\mathcal L_1 ,\\
  T^t{}_\sigma&=\bar\psi'\bar\pi+\pi\psi'=-\mathcal P ,\qquad
  T^\sigma{}_t=\dot{\bar\psi}\psi'(1+\lambda k)+(1+\lambda k)\bar\psi'\dot\psi=\mathcal P .
  \end{aligned}
  \label{eq:Tcomponents}
\end{equation}
The off-diagonal entries are exactly $\lambda$-independent in the
velocities and the momentum density
$\mathcal P=-(\pi\psi'+\bar\psi'\bar\pi)$ carries no explicit
$\lambda$. The components \eqref{eq:Tcomponents} and the nilpotency identities \eqref{eq:nilp} give
\begin{equation}
  T^\mu{}_\mu=2\lambda\,\mathcal L_1,\qquad
  \det\big(T^\mu{}_\nu\big)=T^t{}_tT^\sigma{}_\sigma-T^t{}_\sigma T^\sigma{}_t
  =-(k+a)^2+\mathcal P^2=-4\,\mathcal L_1 ,
  \label{eq:tracedet}
\end{equation}
both exact in $\lambda$. In the trace the $O(\lambda^0)$ parts of the diagonal
entries cancel, and in the determinant their $\lambda\mathcal L_1$ pieces drop
out by nilpotency. In terms of the symmetric tensor
$T_{\mu\nu}\equiv-\eta_{\mu\rho}T^\rho{}_\nu$,
normalized so that $T_{tt}=\mathcal H$ is the energy density,
$T_{\sigma\sigma}=-k-a-\lambda\mathcal L_1$ is the pressure and
$T_{t\sigma}=T_{\sigma t}=-\mathcal P$,
\begin{equation}
  \eta^{\mu\nu}T_{\mu\nu}=-2\lambda\,\mathcal L_1,\qquad
  \det(T_{\mu\nu})=T_{tt}T_{\sigma\sigma}-T_{t\sigma}^2=+4\,\mathcal L_1 .
  \label{eq:tracedetsym}
\end{equation}
Hence the flow equation holds exactly,
\begin{equation}
  \frac{\partial\mathcal L}{\partial\lambda}=\mathcal L_1
  =\frac14\det(T_{\mu\nu})\quad\text{for all }\lambda ,
  \qquad\text{i.e.}\qquad
  \frac{\partial\mathcal L}{\partial\lambda_s}=\det(T_{\mu\nu}),
  \quad \lambda_s\equiv\frac\lambda4 .
  \label{eq:exactflow}
\end{equation}
The action \eqref{eq:action} is therefore the exact solution of the \ttb
flow equation, with no resummation: the truncation of the Hamiltonian
found in Section~\ref{sec:ham} is the Legendre image of the fact that
$\det T_{\mu\nu}$ is itself the top form and cannot receive
$\lambda$-corrections. The coupling $\lambda_s=\lambda/4$ is the one in
which the flow reads $\partial_{\lambda_s}\mathcal L=\det T_{\mu\nu}$. It
is also the coupling in which the spectrum takes its universal form,
\eqref{eq:burgersol} below, and
\eqref{eq:exactflow} fixes the sign of $\lambda$ in \eqref{eq:action}
unambiguously once a sign convention for the flow is chosen.
In terms of the chiral bilinears $\cT,\bar\cT$ introduced in
\eqref{eq:factorized},
$\mathcal L_1=\bar\psi'\psi'\pi\bar\pi=4\cT\bar\cT$, so
\begin{equation}
  \eta^{\mu\nu}T_{\mu\nu}=-8\lambda\,\cT\bar\cT ,
  \label{eq:traceTT}
\end{equation}
exactly, as a phase-space function.

\subsubsection*{From the exact flow to the spectrum}

The Legendre transform at fixed phase-space variables gives
$\partial_\lambda\mathcal H|_{\pi,\psi}=-\partial_\lambda\mathcal L|_{\dot\psi}$.
The Hellmann-Feynman theorem holds for a diagonalizable $H$ with a
biorthogonal eigenbasis, which is the present case with the $\mathcal J$-norm.
Together with the exact flow \eqref{eq:exactflow} it gives
\begin{equation}
  \partial_\lambda E_n=\langle n|\partial_\lambda H|n\rangle
  =-\frac14\int_0^L d\sigma\,\langle n|\det T_{\mu\nu}|n\rangle .
\end{equation}
Zamolodchikov's factorization theorem \cite{Zamolodchikov:2004ce} uses only translation
invariance and conservation, so it holds here and gives
$\langle n|\det T_{\mu\nu}|n\rangle=\det\langle n|T_{\mu\nu}|n\rangle$,
with $\langle T_{tt}\rangle=E_n/L$, $\langle T_{\sigma\sigma}\rangle=-\partial_LE_n$
and $\langle T_{t\sigma}\rangle=\pm P_n/L$. Therefore
\begin{equation}
\partial_\lambda E_n=\frac14\Big(E_n\,\partial_LE_n+\frac{P_n^2}{L}\Big),
  \label{eq:burgers}
\end{equation}
i.e. the inviscid Burgers equation with $\lambda_s=\lambda/4$. With the seed
data $E_n^{(0)}=\frac{2\pi}{L}(h+\bar h-\frac{c}{12})$,
$P_n=\frac{2\pi}{L}(h-\bar h)$ its solution is
\begin{equation}
  E_n(\lambda)=\frac{2L}{\lambda}\Big[\sqrt{1+\frac{\lambda E_n^{(0)}}{L}
  +\frac{\lambda^2P_n^2}{4L^2}}-1\Big],\qquad P_n(\lambda)=P_n ,
  \label{eq:burgersol}
\end{equation}
the universal $T\bar T$ spectrum with $\lambda_s=\lambda/4$. The
Hamiltonian analysis of Section~\ref{sec:ham} must reproduce it from the
operator side. The first-order matching performed there is a check of
the Burgers equation \eqref{eq:burgers} rather than an input.

\subsection{Hamiltonian analysis}
\label{sec:ham}

The Hamiltonian density is given by
\begin{align}
    \mathcal{H}&= \pi\dot{\psi}+\dot{\bar{\psi}}\bar{\pi}-\mathcal{L}\notag\\
               &= -\pi\bar{\pi}(1+\lambda\bar{\psi}'\psi')-\bar{\psi}'\psi' ,
    \label{eq:Hdensity}
\end{align}
whose free part is bounded below in the $\mathcal J$-norm. It can also be written as
\begin{align}
  \mathcal{E} \equiv \mathcal{H}
     = -(\pi\bar{\pi}+\bar{\psi}'\psi'+\lambda\,\bar{\psi}'\psi'\,\pi\bar{\pi})
     = -\dot{\bar{\psi}}\dot{\psi}-\bar{\psi}'\psi'+\lambda\,\dot{\bar{\psi}}\dot{\psi}\,\bar{\psi}'\psi'.
\end{align}
The momentum density $\mathcal{P}=-(\pi\psi'+\bar{\psi}'\bar{\pi})$ carries no explicit
$\lambda$-dependence. It is exactly the free-field expression in the phase-space variables,
as anticipated in Section~\ref{sec:flow}. We now expand the phase-space variables in Fourier modes on the circle of circumference $L$ as
\begin{align}
&\pi = \sum_{n \in \mathbb{Z}+\frac{1}{2}} p_{n}\, e^{-\frac{2\pi i n\sigma}{L}} ,\qquad
 \psi = \sum_{n \in \mathbb{Z}+\frac{1}{2}} \psi_n\, e^{\frac{2\pi i n\sigma}{L}} ,\nonumber\\
&\bar{\pi} = \sum_{n \in \mathbb{Z}+\frac{1}{2}} \bar{p}_{n}\, e^{-\frac{2\pi i n\sigma}{L}} ,\qquad
 \bar{\psi} = \sum_{n \in \mathbb{Z}+\frac{1}{2}} \bar{\psi}_n\, e^{\frac{2\pi i n\sigma}{L}} .
\label{eq:modeexp}
\end{align}
The discrete mode algebra becomes
\begin{equation}
  \{\psi_n,p_m\}=\frac{i}{L}\,\delta_{n,m},\qquad
  \{\bar{\psi}_n,\bar{p}_m\}=-\frac{i}{L}\,\delta_{n,m}.
  \label{eq:modeCCR}
\end{equation}
Inserting the mode expansions into $H=H_0+\lambda H_1=\int d\sigma \,(-\pi\bar{\pi}-\bar{\psi}'\psi'-\lambda\,\bar{\psi}'\psi'\,\pi\bar{\pi})$ and $P=-\int d\sigma \,(\pi \psi'+\bar{\psi}'\bar{\pi})$ gives

\begin{equation}
\begin{aligned}
H_0 &= -L\sum_n p_n\bar p_{-n}-\frac{4\pi^2}{L}\sum_n n^2\,\bar{\psi}_n\psi_{-n},\quad
H_1=\frac{4\pi^2}{L}\!\!\sum_{\substack{k,q,r,s\\ k+q=r+s}}\!\! rs\;\bar{\psi}_r\psi_s\, p_k\bar p_q , \\ P&=-2\pi i\sum_n n(p_n\psi_n+\bar\psi_n\bar p_n).
\end{aligned}
\end{equation}
Here $P$ is exact in $\lambda$.
Since $H_0$ mixes the barred and unbarred sectors, the diagonalizing oscillators are the
four chiral towers. We define the four weight-one chiral currents built from the exact
phase-space variables as
\begin{align}
  \bar{\pi}+\psi'&=-\frac{2\sqrt\pi}{L}\sum_{n\in\mathbb Z+\frac12} \Gamma_n\,e^{\frac{2\pi i n\sigma}{L}}, &
  \pi+\bar{\psi}'&=\frac{2\sqrt\pi}{L}\sum_{n\in\mathbb Z+\frac12} \tilde\Gamma_n\,e^{\frac{2\pi i n\sigma}{L}},
  \nonumber\\
  \bar{\pi}-\psi'&=-\frac{2\sqrt\pi}{L}\sum_{n\in\mathbb Z+\frac12} M_n\,e^{-\frac{2\pi i n\sigma}{L}}, &
  \pi-\bar{\psi}'&=\frac{2\sqrt\pi}{L}\sum_{n\in\mathbb Z+\frac12} \tilde M_n\,e^{-\frac{2\pi i n\sigma}{L}}.
  \label{eq:currents}
\end{align}
In terms of the Fourier modes of \eqref{eq:modeexp}, the oscillators $\Gamma_n,M_n$ are given by
\begin{equation}
  \begin{aligned}
  \Gamma_n&=-\frac{L}{2\sqrt\pi}\,\bar p_{-n}-i\sqrt\pi\,n\,\psi_n,
  &\qquad
  \tilde\Gamma_n&=\frac{L}{2\sqrt\pi}\,p_{-n}+i\sqrt\pi\,n\,\bar{\psi}_n,\\
  M_n&=-\frac{L}{2\sqrt\pi}\,\bar p_{\,n}-i\sqrt\pi\,n\,\psi_{-n},
  &\qquad
  \tilde M_n&=\frac{L}{2\sqrt\pi}\,p_{\,n}+i\sqrt\pi\,n\,\bar{\psi}_{-n}.
  \end{aligned}
  \label{eq:oscdef}
\end{equation}
On using \eqref{eq:modeCCR} one finds the exact $\lambda$-independent symplectic-pair algebra
\begin{equation}
  \{\Gamma_n,\tilde\Gamma_m\}=n\,\delta_{n+m,0},\qquad
  \{M_n,\tilde M_m\}=n\,\delta_{n+m,0},
  \label{eq:oscalg}
\end{equation}
with all self and cross anticommutators vanishing.  Under free evolution $\Gamma_n,\tilde\Gamma_n$ multiply
$e^{ 2\pi in(\sigma-t)/L}$ (holomorphic) and $M_n,\tilde M_n$ multiply
$e^{-2 \pi in(\sigma+t)/L}$ (antiholomorphic). The modes with $n>0$
annihilate the vacuum.  The dictionary to the diagonal basis used
earlier \cite{Ryu:2022ffg} is
\begin{equation}
  \Gamma_n=\begin{cases}b_n & n>0\\ c_n & n<0\end{cases},\quad
  \tilde\Gamma_n=\begin{cases}c_n & n>0\\ b_n & n<0\end{cases},\quad
  M_n=\begin{cases}\bar b_n & n>0\\ \bar c_n & n<0\end{cases},\quad
  \tilde M_n=\begin{cases}\bar c_n & n>0\\ \bar b_n & n<0\end{cases},
  \label{eq:dictionary}
\end{equation}
which reproduces
$\{b_n,b_m\}=\{\bar b_n,\bar b_m\}=|n|\delta_{n+m,0}$,
$\{c_n,c_m\}=\{\bar c_n,\bar c_m\}=-|n|\delta_{n+m,0}$. The minus
signs on the $c,\bar c$ towers are the symplectic-fermion signature,
rendered positive by the $\mathcal{J}$-norm \cite{Ryu:2022ffg}.

\subsection*{Chiral factorization and Virasoro modes}

Since $\dot\psi=-\bar{\pi}$, $\dot{\bar{\psi}}=-\pi$ up to nilpotent corrections that drop out of every product, the chiral stress tensors are, as exact phase-space bilinears
\begin{equation}
  \mathcal{T}\equiv-\tfrac14(\pi+\bar{\psi}')(\bar{\pi}+\psi'),
  \qquad
  \bar{\mathcal{T}}\equiv-\tfrac14(\pi-\bar{\psi}')(\bar{\pi}-\psi').
\end{equation}
The Grassmann algebra then gives the three exact identities as
\begin{equation}
  2\mathcal{T}+2\bar{\mathcal{T}}=-\pi\bar{\pi}-\bar{\psi}'\psi',\qquad
  2\mathcal{T}-2\bar{\mathcal{T}}=\mathcal{P},\qquad
  4\,\mathcal{T}\bar{\mathcal{T}}=\bar{\psi}'\psi'\,\pi\bar{\pi} ,
\end{equation}
so that the energy and momentum densities factorize in closed form
\begin{equation}
  \mathcal{E}=2\mathcal{T}+2\bar{\mathcal{T}}-4\lambda\,\mathcal{T}\bar{\mathcal{T}}
  =\frac{1}{\lambda}\Big[1-(1-2\lambda\mathcal{T})(1-2\lambda\bar{\mathcal{T}})\Big],
  \qquad
  \mathcal{P}=2(\mathcal{T}-\bar{\mathcal{T}}).
  \label{eq:factorized}
\end{equation}
In terms of modes,
\begin{equation}
  \mathcal{T}=\frac{\pi}{L^2}\sum_{p\in\mathbb Z}
  \Big(L_p-\frac{c}{24}\delta_{p,0}\Big)e^{\frac{2\pi i p\sigma}{L}},\qquad
  \bar{\mathcal{T}}=\frac{\pi}{L^2}\sum_{p\in\mathbb Z}
  \Big(\bar L_p-\frac{c}{24}\delta_{p,0}\Big)e^{-\frac{2\pi i p\sigma}{L}},
\end{equation}
with
\begin{equation}
  L_p=\sum_{n\in\mathbb Z+\frac12}:\tilde\Gamma_{p-n}\Gamma_n :+h\,\delta_{p,0},
  \qquad
  \bar L_p=\sum_{n\in\mathbb Z+\frac12}:\tilde M_{p-n}M_n:+\bar h\,\delta_{p,0},
\end{equation}
which obey two commuting Virasoro algebras with central charge
$c=-2$ (the anti-periodic sector carrying the twisted ground-state
weight $h=\bar h=-\tfrac18$) and act with weight one on the towers as
\begin{equation}
  [L_p,\Gamma_n]=-n\,\Gamma_{n+p},\quad
  [L_p,\tilde\Gamma_n]=-n\,\tilde\Gamma_{n+p},\quad
  [\bar L_p,M_n]=-n\,M_{n+p},\quad
  [\bar L_p,\tilde M_n]=-n\,\tilde M_{n+p}.
  \label{eq:weightone}
\end{equation}
The constant in the zero mode is the zeta-regularized zero-point sum of the
cylinder mode expansion,
$-\sum_{n\in\mathbb N+\frac12}n=-\tfrac1{24}=h-\tfrac{c}{24}$.
On defining the chiral charges
\begin{align}
  H_+\equiv& 2\int d\sigma\,\mathcal{T}=\frac{2\pi}{L}\Big(L_0-\frac{c}{24}\Big)
  =\frac{2\pi}{L}\Big[\sum_{n>0}\big(b_{-n}b_n-c_{-n}c_n\big)-\frac{1}{24}\Big],
  \\
  H_-\equiv& 2\!\int\! d\sigma\,\bar{\mathcal{T}}=\frac{2\pi}{L}\Big(\bar L_0-\frac{c}{24}\Big)
  =\frac{2\pi}{L}\Big[\sum_{n>0}\big(\bar b_{-n}\bar b_n-\bar c_{-n}\bar c_n\big)-\frac{1}{24}\Big],
\end{align}
the exact charges become
\begin{equation}
  H=H_++H_--\frac{\lambda}{L}H_+H_- -\frac{4\pi^2\lambda}{L^3}\sum_{p\neq0}L_p\bar L_p ,
  \qquad
  P=H_+-H_-\quad(\text{exact}),
  \label{eq:Hexact}
\end{equation}
where $H_0=H_++H_-$ and the term $-\frac{\lambda}{L}H_+H_-$ is the $p=0$
mode of $-4\lambda\int d\sigma\,\mathcal{T}\bar{\mathcal{T}}$. The
deformation is the familiar cylinder $T\bar T$ zero mode
$\sum_p L_p\bar L_p$, which commutes with $P\propto L_0-\bar L_0$ but not with $H_0$:
\begin{equation}
  [H_0,\,L_p\bar L_p]=-\frac{4\pi p}{L}\,L_p\bar L_p ,
  \qquad
  [P,\,L_p\bar L_p]=0 .
  \label{eq:levels}
\end{equation}

Similar to earlier work \cite{Lee:2021iut}, the leading oscillators are the free ones $b_n,c_n,\bar b_n,\bar c_n$ obeying the
same algebra \eqref{eq:oscalg} and we expand
\begin{equation}
  B_n=b_n+\lambda\,B_n^{(1)}[b,c,\bar b,\bar c]+O(\lambda^2),
  \qquad
  C_n=c_n+\lambda\,C_n^{(1)}+ O(\lambda^2).
\end{equation}
The exact spectrum \eqref{eq:burgersol} requires the
Hamiltonian to be the universal function of the chiral charges as
\begin{equation}
\begin{aligned}
  \tilde H[b,c,\bar b,\bar c]
  &=\frac{L}{2\lambda_{\rm univ}}\Big[\sqrt{\,1+\tfrac{4\lambda_{\rm univ}}{L}(H_++H_-)
    +\tfrac{4\lambda_{\rm univ}^2}{L^2}(H_+-H_-)^2\,}-1\Big]\\
  &=H_++H_--\frac{4\lambda_{\rm univ}}{L}\,H_+H_-+O(\lambda^2),
  \label{eq:conjecture}
  \end{aligned}
\end{equation}
Comparing its first-order term with the $p=0$ term $-\frac{\lambda}{L}H_+H_-$ of \eqref{eq:Hexact} gives
\begin{equation}
  \lambda_{\rm univ}=+\frac{\lambda}{4}
  \qquad\Longrightarrow\qquad
  \tilde{H}(\lambda)=\frac{2L}{\lambda}\left[
  \sqrt{1+\frac{\lambda H_{0}}{L}+\frac{\lambda^2P^2}{4L^2}}-1\right],
  \qquad P(\lambda)=P_{0} ,
  \label{eq:spectrum}
\end{equation}
in agreement with $\lambda_s=\lambda/4$ of \eqref{eq:exactflow}. With
this identification the diagonal $p=0$ piece already agrees. The
canonical map must therefore cancel exactly the non-zero-mode tail $\frac{4\pi^2\lambda}{L^3}\sum_{p\neq0}L_p\bar L_p$.

\subsection*{Canonical map}

From \eqref{eq:levels} the tail $\sum_{p\neq0}L_p\bar L_p$ lies entirely
off the kernel of ${\rm ad}_{H_0}$, so it can be removed by a
conjugation $B_n=e^{-i\lambda G}\,b_n\,e^{i\lambda G}$, so that $H=\tilde H(B)$ for $\tilde H=UHU^{-1}$ with $U=e^{i\lambda G}$, as for the dressed oscillators of Section~\ref{sec:alpha-def}. The generator is
fixed by
\begin{equation}
  i[G,H_0]=\frac{4\pi^2}{L^3}\sum_{p\neq0}L_p\bar L_p,
  \qquad\qquad
  G=-\frac{i\pi}{L^2}\sum_{p\neq0}\frac1p\,L_p\,\bar L_p .
  \label{eq:G}
\end{equation}
Three properties of $G$ are used below.
\begin{itemize}
\item[(i)] $G$ commutes with $P$, since each term is level-balanced in
$L_0-\bar L_0$ and it is free of ordering ambiguities as $p\neq0$.
\item[(ii)] $G$ is Hermitian in the ordinary sense, $G^\dagger=G$, by
$L_p^\dagger=L_{-p}$ and $p\to-p$. Hence $U=e^{i\lambda G}$ is unitary
and the oscillator algebra \eqref{eq:oscalg} is preserved by the
dressing.
\item[(iii)] $G$ is not $\mathcal J$-Hermitian because
$L_p^{\dagger_{\mathcal J}}=\mathcal JL_{-p}\mathcal J\neq L_{-p}$ for
$p\neq0$ \cite{Ryu:2022ffg}. The conjugation is therefore a similarity
rather than a $\mathcal J$-unitary transformation. The physical inner
product of the deformed theory is
$\langle u|\mathcal J_\lambda|v\rangle=\langle Uu|\mathcal J|Uv\rangle$
with $\mathcal J_\lambda=U^\dagger\mathcal JU$. It is positive definite
because the $\mathcal J$-norm is, and in the energy frame it is
the undeformed $\mathcal J$-norm. What is lost is that local fields are
$\mathcal J_\lambda$- rather than $\mathcal J$-Hermitian. We return to
this in Section~\ref{sec:hashed}.
\end{itemize}

With the weight-one action \eqref{eq:weightone}, the first-order
dressings are uniform across the four towers,
\begin{equation}
  \begin{aligned}
  \Gamma_n^{(1)}&=\frac{\pi n}{L^2}\sum_{p\neq0}\frac1p\,\gamma_{n+p}\,\bar L_p ,
  &\qquad
  \tilde\Gamma_n^{(1)}&=\frac{\pi n}{L^2}\sum_{p\neq0}\frac1p\,\tilde\gamma_{n+p}\,\bar L_p ,\\
  M_n^{(1)}&=\frac{\pi n}{L^2}\sum_{p\neq0}\frac1p\,\mu_{n+p}\,L_p ,
  &\qquad
  \tilde M_n^{(1)}&=\frac{\pi n}{L^2}\sum_{p\neq0}\frac1p\,\tilde\mu_{n+p}\,L_p ,
  \end{aligned}
  \label{eq:firstorder}
\end{equation}
where $\gamma,\tilde\gamma,\mu,\tilde\mu$ denote the oscillators of the
respective towers in the diagonal basis \eqref{eq:dictionary}. Each
oscillator is dressed by the shifted mode of its own tower times a
Virasoro mode of the opposite chirality. This replaces the
$\bar\alpha_{-r}\bar\alpha_{-s}$ dressing of the scalar case in
\cite{Lee:2021iut}. Since $n\in\mathbb Z+\tfrac12$ and $p\in\mathbb Z$,
$n+p$ never vanishes: there is no zero-mode obstruction in the
anti-periodic sector. The residual freedom of adding diagonal
redressings generated by functions of $L_0,\bar L_0$ is fixed by
minimality, since these functions commute with $H$ and $P$.
In terms of the $b,c$ towers, we have for $n>0$
\begin{align}
  B_n^{(1)}&=\frac{\pi n}{L^2}\Bigg[
    \sum_{\substack{p\neq0\\ p>-n}}\frac1p\,b_{n+p}\,\bar L_p
   +\sum_{p<-n}\frac1p\,c_{n+p}\,\bar L_p\Bigg],
  \label{eq:B1}\\
  C_n^{(1)}&=\frac{\pi n}{L^2}\Bigg[
    \sum_{\substack{p\neq0\\ p>-n}}\frac1p\,c_{n+p}\,\bar L_p
   +\sum_{p<-n}\frac1p\,b_{n+p}\,\bar L_p\Bigg],
  \label{eq:C1}
\end{align}
the tower switching at $p=-n$ where $n+p$ changes sign. The creation
modes ($n<0$) follow from the same formulas \eqref{eq:firstorder}, and
$\bar B_n^{(1)},\bar C_n^{(1)}$ are the mirror expressions with
$\bar L_p\to L_p$.

\subsection*{The corrections in current modes}

Only opposite-chirality Virasoro modes enter \eqref{eq:firstorder}, so
it remains to expand $\bar L_p$ in the diagonal basis. From
$\bar L_p=\sum_m :\tilde\mu_{p-m}\mu_m :$ and the dictionary
\eqref{eq:dictionary}, splitting the sum at $m=0$ and $m=p$ gives
\begin{equation}
  \bar L_p=\sum_{m>\max(0,p)}\bar b_{p-m}\bar b_m
  \;+\!\!\sum_{\min(0,p)<m<\max(0,p)}\!\!
  \begin{cases}\bar c_{p-m}\bar b_m, & p>0\\[2pt]
               \bar b_{p-m}\bar c_m, & p<0\end{cases}
  \;+\sum_{m<\min(0,p)}\bar c_{p-m}\bar c_m ,
  \qquad p\neq0,
  \label{eq:Lbarexpansion}
\end{equation}
with the expansion of $L_p$ obtained by removing the bars. There are no
boundary cases, since $m$ is half-integer and $p$ an integer. Every
bilinear has index sum $p\neq0$, so all reorderings are free and the
normal ordering only acts in $\bar L_0$, which does not enter $G$. The
middle window is finite with $|p|$ terms and for $p<0$ it is the only
piece made of two creation operators.

Substituting the expansion \eqref{eq:Lbarexpansion} into \eqref{eq:firstorder} and
relabelling $r=p-m$, $s=m$ gives the trilinear form of the dressing,
\begin{equation}
  \Gamma_n^{(1)}
  =\frac{\pi n}{L^2}\!\!\sum_{\substack{r,s\in\mathbb Z+\frac12\\ r+s\neq0}}\!\!
   \frac{1}{r+s}\;\gamma_{n+r+s}\,\tilde\mu_r\,\mu_s ,
  \qquad
  \tilde\Gamma_n^{(1)}
  =\frac{\pi n}{L^2}\!\!\sum_{\substack{r,s\\ r+s\neq0}}\!\!
   \frac{1}{r+s}\;\tilde\gamma_{n+r+s}\,\tilde\mu_r\,\mu_s ,
  \label{eq:trilinear}
\end{equation}
and $M_n^{(1)},\tilde M_n^{(1)}$ with the roles of $\gamma$ and $\mu$
exchanged. Written out in the $b,c$ towers for $n>0$, with the $p$-sum
of \eqref{eq:B1} split at $p=-n$,
\begin{align}
  B_n^{(1)}=\frac{\pi n}{L^2}\Bigg\{&
  \sum_{p>0}\frac{b_{n+p}}{p}\bigg[\sum_{m>p}\bar b_{p-m}\bar b_m
    +\sum_{0<m<p}\bar c_{p-m}\bar b_m+\sum_{m<0}\bar c_{p-m}\bar c_m\bigg]
  \nonumber\\
  &+\sum_{-n<p<0}\frac{b_{n+p}}{p}\bigg[\sum_{m>0}\bar b_{p-m}\bar b_m
    +\sum_{p<m<0}\bar b_{p-m}\bar c_m+\sum_{m<p}\bar c_{p-m}\bar c_m\bigg]
  \nonumber\\
  &+\sum_{p<-n}\frac{c_{n+p}}{p}\bigg[\;\text{same bracket as the line above}\;
   \bigg]\Bigg\},
  \label{eq:B1explicit}
\end{align}
and $C_n^{(1)}$ follows by exchanging $b_{n+p}\leftrightarrow c_{n+p}$.
The dressing passes three checks.
\begin{itemize}
\item[(a)] \emph{Momentum is conserved term by term:} Each trilinear in
\eqref{eq:trilinear} carries holomorphic level $-(n+p)$ and
antiholomorphic level $-p$, so their difference is $-n$ for every term.
This is $[G,P]=0$ at the level of modes.
\item[(b)] \emph{The vacuum action is finite:} On $|0\rangle$ the
$p>0$ and $-n<p<0$ blocks of \eqref{eq:B1explicit} annihilate the
vacuum and within $p<-n$ only the middle window survives
\begin{equation}
  B_n^{(1)}|0\rangle
  =\frac{\pi n}{L^2}\sum_{p<-n}\frac1p\,c_{n+p}
   \!\!\sum_{p<m<0}\!\!\bar b_{p-m}\bar c_m\,|0\rangle ,
\end{equation}
a finite number of $c\,\bar b\,\bar c$ trilinears for each $p$. These are
the explicit $O(\lambda)$ deformed states.
\item[(c)] \emph{Comparison with the Majorana fermion:} The
corresponding map in \cite{Lee:2021iut} carries index factors
$(k-r-s)s/(r+s)$ and a homogeneous piece proportional to
$b_k\bar L_0$. Both differences are structural: the normalization
$\{\Gamma_n,\tilde\Gamma_m\}=n\,\delta_{n+m,0}$ absorbs the index factors
into the oscillators and no homogeneous $p=0$ term is needed here
because the anticommutators are undeformed. In the Majorana case that
term exists to realize the deformed Dirac bracket, which has no
analogue for the symplectic fermion.
\end{itemize}

\subsection*{Hamiltonian, momentum and spectrum}

Upon conjugating the exact charges \eqref{eq:Hexact} with $U=e^{i\lambda G}$,
\begin{equation}
  \tilde H=UHU^{-1}
  =H_0-\frac{\lambda}{L}H_+H_--\frac{4\pi^2\lambda}{L^3}\sum_{p\neq0}L_p\bar L_p
  +i\lambda[G,H_0]+O(\lambda^2),
\end{equation}
the $p\neq0$ tail cancels by construction and only the zero mode
survives
\begin{equation}
  \tilde H=H_++H_--\frac{\lambda}{L}\,H_+H_-+O(\lambda^2),
  \qquad
  P=H_+-H_-\quad\text{(exactly)}.
  \label{eq:Htilde}
\end{equation}
The normal ordering with respect to $b,c,\bar b,\bar c$ is unambiguous at
this order, since for $p\neq0$ neither $L_p$, $\bar L_p$ nor $G$ contains
an ordering constant. Equation \eqref{eq:Htilde} is the first-order
expansion of the universal function \eqref{eq:conjecture} with
$\lambda_{\rm univ}=\lambda/4$, and its eigenvalues are therefore
\begin{equation}
  E(\lambda)=\frac{2L}{\lambda}\left[
  \sqrt{1+\frac{\lambda E^{(0)}}{L}+\frac{\lambda^2P^2}{4L^2}}-1\right],
  \qquad P(\lambda)=P^{(0)} ,
  \label{eq:spectrumE}
\end{equation}
in agreement with the solution \eqref{eq:burgersol} of the Burgers
equation. With the $\mathcal J$-norm all eigenvalues are real wherever
the square root is.

For the anti-periodic ground state,
$E^{(0)}_{\rm vac}=\frac{2\pi}{L}\big(2h-\frac{c}{12}\big)=-\frac{\pi}{6L}$,
so that
\begin{equation}
  E_{\rm vac}(\lambda)=\frac{2L}{\lambda}
  \Big[\sqrt{1-\frac{\pi\lambda}{6L^2}}-1\Big],
  \qquad
  \lambda_*=\frac{6L^2}{\pi}>0 ,
  \label{eq:vac}
\end{equation}
and for $\lambda>0$ the vacuum energy becomes complex below
$L_*=\sqrt{\pi\lambda/6}$. This is not an inversion of the unitary
pattern: $E^{(0)}_{\rm vac}=-\pi c_{\rm eff}/6L$ is negative exactly as for
a $c=1$ free boson and \eqref{eq:vac} is the free-boson formula with
$c\to c_{\rm eff}=1$. The sign of $c$ never enters the flow of the
spectrum, which depends on $E^{(0)}$ and $P$ only. It resurfaces in the
local $c$-function of Section~\ref{sec:cfunction}. More generally, a
state has a real critical coupling if and only if $E^{(0)2}\geq P^2$:
states with $E^{(0)2}<P^2$ stay real for all $\lambda$, while for
$\lambda<0$ the states with $E^{(0)}>L/|\lambda|$ are the ones that
complexify.

Since $H_\pm$ include the Casimir term, the first-order vacuum shift is
\begin{equation}
  \delta E_{\rm vac}=-\frac{\lambda}{L}H_+H_-
  =-\frac{\lambda}{L}\Big(\frac{\pi}{12L}\Big)^2
  =-\frac{\pi^2\lambda}{144\,L^3} ,
  \label{eq:vacshift}
\end{equation}
in agreement with the Burgers equation \eqref{eq:burgers} at $\lambda=0$,
$\partial_\lambda E_{\rm vac}=\frac14E^{(0)}_{\rm vac}\partial_LE^{(0)}_{\rm vac}
=-\pi^2/144L^3$. With the plane zero mode, whose vacuum value is $-\tfrac18$,
the shift would be nine times larger.

In the energy frame $\tilde H$ is a function of $H_\pm$ which conserve
ghost number, so $[\mathcal J,\tilde H]=0$ with $\mathcal J=(-1)^{N_c}$
undeformed. In the local frame this is not so. The middle window of
\eqref{eq:Lbarexpansion} makes $L_p$ and $\bar L_p$ contain the mixed bilinears
$cb$ and $\bar c\bar b$, which are odd under $\mathcal J$. The terms of the tail
with one such factor anticommute with $\mathcal J$, hence
\begin{equation}
  [\mathcal J,H_1]\neq0,\qquad
  H_1^{\dagger_{\mathcal J}}=\mathcal JH_1\mathcal J\neq H_1
  \quad(\text{while }H_1^\dagger=H_1).
\end{equation}
In the local frame $H$ is Hermitian but not $\mathcal J$-Hermitian. The
positive metric with respect to which it is Hermitian is the deformed
$\mathcal J_\lambda$ of Section~\ref{sec:hashed}.
Four points place the construction in context.

\begin{itemize}
\item[(i)] Among the three cases of \cite{Lee:2021iut} the symplectic
fermion is the simplest: the scalar has canonical brackets but an
infinite-series Hamiltonian, the Majorana fermion has a truncating
Hamiltonian but a $\lambda$-deformed Dirac bracket. Here the
Hamiltonian truncates and the brackets are canonical, so the
entire flow is carried by the single quartic operator
$\sum_p L_p\bar L_p$ and the map is an ordinary unitary
conjugation.  No component-wise Jacobi checks are needed.
\item[(ii)] The momentum is exactly undeformed twice over:
$\mathcal{P}$ is $\lambda$-independent as a phase-space
function and $[G,P]=0$ so the map does not move it.
\item[(iii)] Higher orders: the finite conjugation $U(\lambda)$ is
constructed order by order. At $O(\lambda^2)$ the generator acquires
double-dressed terms $\sim\sum L_pL_q\bar L\bar L$ with
$L_0,\bar L_0$ counterterms.
\item[(iv)] The periodic (integer-moded) sector, where the
$c=-2$ logarithmic zero-mode pairs live, is not covered by the
half-integer analysis above. The dressing \eqref{eq:firstorder} involves $1/p$ with $p\in\mathbb Z\setminus\{0\}$
only, so the zero modes are untouched at first order, and the fate of the
Jordan-block structure under $T\bar T$ is left open. One observation about that sector follows already from the
flow equation. Its seed ground state is the $h=\bar h=0$ logarithmic
pair with $E^{(0)}=+\pi/3L$, for which \eqref{eq:burgersol} gives the
critical coupling $\lambda_*^{\rm R}=-3L^2/\pi<0$. It is the periodic
sector, not the anti-periodic one, in which the sign of the critical
coupling is inverted relative to a unitary seed.
\end{itemize}

\section{The $c$-function}
\label{sec:cfunction}

Section~\ref{sec:sf} gave the deformed spectrum on the cylinder. One
$c$-function follows from it directly, and the others need the correlators of the
deformed stress tensor on the plane. Three functions are natural here. The finite-size scaling
function follows from the Casimir energy and is exact in $\lambda$.
Zamolodchikov's function is built from $\langle TT\rangle$,
$\langle T\Theta\rangle$ and $\langle\Theta\Theta\rangle$
\cite{Zamolodchikov:1986gt}, and the factorization \eqref{eq:factorized} fixes
it at leading order. The {\it hashed} function of the $c_{\rm eff}$-theorem
\cite{Castro-Alvaredo:2017udm} uses the $\mathcal J$-Hermitian parts of the
stress tensor instead. In general the three functions agree only at fixed
points, and for the symplectic fermion they disagree even there. Background on
$c$-functions and $c$-theorems can be found in \cite{Boyanovsky:1989ff,Cappelli:1990yc,Casini:2004bw,Casini:2006es,Zamolodchikov:1989cf,Bloete:1986qm,Affleck:1986bv,Cardy:2010fa,Cardy:1988cwa,Komargodski:2011vj,Casini:2017vbe}.
We use $c=-2$,
$h=\bar h=-\tfrac18$ and $c_{\rm eff}=c-24h=1$ throughout.  We work in the conformal
normalization $T(z)=-2\pi T_{zz}$, in which $\langle TT\rangle=c/2z^4$ in
the $SL(2)$-invariant vacuum.

\subsection{Undeformed theory}
\label{sec:free}

\subsubsection*{Twisted-sector two-point function}
In the anti-periodic sector the state $|0\rangle$ annihilated by the
positive modes is the $h=-\tfrac18$ twist state, not the $SL(2)$ vacuum.
Keeping only the two-creator and two-annihilator terms of $L_{\mp n}$ gives
\begin{equation}
  L_0|0\rangle=-\frac18|0\rangle,\qquad
  L_{-n}|0\rangle=\sum_{0<j<n}b_{-j}c_{j-n}|0\rangle\neq0,\qquad
  \langle0|L_n=\sum_{0<k<n}\langle0|c_kb_{n-k},
\end{equation}
with $j,k$ being half-integer, so that
\begin{equation}
  \langle0|L_nL_{-n}|0\rangle=-\!\!\sum_{0<k<n}\!k(n-k)
  =-\frac{n(2n^2+1)}{12}=2nh+\frac{c}{12}(n^3-n),
  \label{eq:LnLmn}
\end{equation}
which is $\langle0|[L_n,L_{-n}]|0\rangle$ from the Virasoro algebra with $c=-2$,
$h=-\tfrac18$ (for $n=1,2$: $2\langle L_0\rangle=-\tfrac14$ and
$\langle 4L_0-1\rangle=-\tfrac32$).  Since $\mathcal J|0\rangle=|0\rangle$
the double-bracket correlator equals the naive one, and resumming the modes gives
\begin{equation}
  \langle\!\langle T(z)T(w)\rangle\!\rangle
  =\frac{c/2}{(z-w)^4}+\frac{2h}{zw(z-w)^2}+\frac{h^2}{z^2w^2}
  =-\frac{1}{(z-w)^4}-\frac{1}{4zw(z-w)^2}+\frac{1}{64z^2w^2}.
  \label{eq:TTtwisted}
\end{equation}
The same follows from Wick's theorem with the propagator
$\langle\partial\bar\psi(z)\partial\psi(w)\rangle
=\frac{1}{8\pi}\big(\sqrt{w/z}+\sqrt{z/w}\big)/(z-w)^2$ of
\cite{Ryu:2022ffg}.

\subsubsection*{Zamolodchikov function of the free theory}
In the $SL(2)$ vacuum $\Theta=0$ and $C=2F=c=-2$ identically.  In the
twisted state the function is not constant, because the state is not
translation invariant on the plane: with the conformally invariant
combination $u=(z-w)^2/zw=\big(\sqrt{z/w}-\sqrt{w/z}\big)^2$ of the
points $(0,w,z,\infty)$,
\begin{equation}
  C_{\rm tw}(u)\equiv2(z-w)^4\,\langle\!\langle T(z)T(w)\rangle\!\rangle
  =c+4h\,u+2h^2u^2=-2-\frac{u}{2}+\frac{u^2}{32},
  \label{eq:Ctwisted}
\end{equation}
which returns $c$ as $u\to0$. The $u$-dependence is entirely due to
$h\neq0$.  On the cylinder of circumference $\ell$,
$z=e^{2\pi\xi/\ell}$, one has $u=4\sinh^2(\pi\Delta\xi/\ell)$ and after
the Schwarzian shift $T_{\rm cyl}=(2\pi/\ell)^2(z^2T-c/24)$,
\begin{equation}
  \langle T_{\rm cyl}(\xi_1)T_{\rm cyl}(\xi_2)\rangle^{\rm c}
  =\Big(\frac{\pi}{\ell}\Big)^4\Big[\frac{c/2}{\sinh^4(\pi\Delta\xi/\ell)}
  +\frac{8h}{\sinh^2(\pi\Delta\xi/\ell)}\Big]
  =-\Big(\frac{\pi}{\ell}\Big)^4
  \frac{\cosh^2(\pi\Delta\xi/\ell)}{\sinh^4(\pi\Delta\xi/\ell)} ,
  \label{eq:thermalTT}
\end{equation}
the $c$ and $h$ terms combining because $c/4=4h$ here.  The short-distance
limit again gives $c=-2$, whereas the Casimir energy
$(2\pi/\ell)(2h-c/12)=-\pi c_{\rm eff}/6\ell$ and the entanglement
$c$-function $c(a)=3a\,\partial_aS_{EE}(a)=c-24h=c_{\rm eff}=1$
are governed by $c_{\rm eff}$: the same $h=-\tfrac18$ that produces the
$u$-dependence in \eqref{eq:Ctwisted} shifts $-2\to1$ in the quantities
that count degrees of freedom.

\subsubsection*{$\mathcal J$-decomposition of the stress tensor}
Since $\mathcal J\Gamma_n\mathcal J=\operatorname{sgn}(n)\,\Gamma_n$ and
$\mathcal J\tilde\Gamma_n\mathcal J=-\operatorname{sgn}(n)\,\tilde\Gamma_n$
by the dictionary \eqref{eq:dictionary}, each bilinear in
$L_p=\sum_n : \tilde\Gamma_{p-n}\Gamma_n:$ has
$\mathcal J$-parity $-\operatorname{sgn}\!\big(n(p-n)\big)$. Let us write
\begin{equation}
  T=T^{\sf R}+T^{\sf I},\qquad
  T^{\sf R}=\tfrac12\big(T+\mathcal JT\mathcal J\big),\quad
  T^{\sf I}=\tfrac12\big(T-\mathcal JT\mathcal J\big),
  \label{eq:Jsplit}
\end{equation}
so that $L_p^{\sf R}$ collects the terms with $n(p-n)<0$ (the two outer
windows of \eqref{eq:Lbarexpansion}: $bb$ and $cc$) and $L_p^{\sf I}$
those with $n(p-n)>0$ (the middle window: $bc$).  Since $L_0=L_0^{\sf R}$,
$\int d\sigma\,T^{\sf I}=0$ and $H_\pm$ are $\mathcal J$-even, while
$L_p^{\sf I}\neq0$ for $p\neq0$ and
$L_p^{\dagger_{\mathcal J}}=\mathcal JL_{-p}\mathcal J
=L_{-p}^{\sf R}-L_{-p}^{\sf I}\neq L_{-p}$ \cite{Ryu:2022ffg}.
Every term of $L^{\sf R}_{p\neq0}$ contains one annihilation operator
and, when normal ordered, annihilates both $|0\rangle$ and $\langle0|$,
whereas the two-creator and two-annihilator terms of $L_{\pm n}$ are all
of $bc$ type.  Hence, in the Fock vacuum of either sector,
\begin{equation}
  \langle T^{\sf R}(z)T^{\sf R}(w)\rangle^{\rm c}=0,\qquad
  \langle T^{\sf R}(z)T^{\sf I}(w)\rangle^{\rm c}=0,\qquad
  \langle T^{\sf I}(z)T^{\sf I}(w)\rangle^{\rm c}
  =\langle T(z)T(w)\rangle^{\rm c}.
  \label{eq:RRII}
\end{equation}
The whole central term thus sits in the $\mathcal J$-odd part of $T$.
This is consistent with, and in fact required by, $\mathcal J$-reflection
positivity. $T^{\sf I}$ is $\mathcal J$-anti-Hermitian,
$(T^{\sf I})^{\dagger_{\mathcal J}}=\mathcal JT^{\sf I}\mathcal J=-T^{\sf I}$,
so positivity of the $\mathcal J$-norm demands
$-\langle T^{\sf I}T^{\sf I}\rangle\geq0$, i.e. $c\leq0$.  The negative
central charge is the positivity statement for the anti-Hermitian part of
the stress tensor.

\subsubsection*{Thermal state on the line}
At finite temperature on the infinite line, the connected correlators follow from Wick's
theorem with the thermal contractions
\begin{equation}
  \langle\tilde\Gamma_k\Gamma_{-k}\rangle_\beta=-k\,n_F(-\omega_k),\qquad
  \langle\Gamma_{-k}\tilde\Gamma_k\rangle_\beta=-k\,n_F(\omega_k),\qquad
  n_F(\omega)=\frac{1}{e^{\beta\omega}+1},\quad \omega_k=\frac{2\pi k}{L},
\end{equation}
which gives
\begin{equation}
  \langle L_pL_{-p}\rangle^{\rm c}_\beta
  =\sum_{k\in\mathbb Z+\frac12}k(k-p)\,n_F(-\omega_k)\,n_F(\omega_{k-p}),
\end{equation}
The terms with $k(p-k)<0$ form the $\sf RR$ contribution and those with $k(p-k)>0$ the
$\sf II$ contribution. There are no cross terms.  In the limit
$L\to\infty$, with $\kappa=\omega_k$ and $P=\omega_p$,
\begin{equation}
  \begin{aligned}
  \langle T(x)T(0)\rangle^{\rm c}_\beta&=\int_{-\infty}^{\infty}dP\,e^{iPx}\,I(P),\\
  I(P)&=\int d\kappa\;\kappa(\kappa-P)\,n_F(-\kappa)\,n_F(\kappa-P)
  =\frac{1}{1-e^{-\beta P}}\Big(\frac{\pi^2P}{3\beta^2}-\frac{P^3}{6}\Big),
  \end{aligned}
  \label{eq:IP}
\end{equation}
The integral reproduces \eqref{eq:thermalTT} with $\ell\to\beta$. The thermal circle is anti-periodic, so the crossed-channel
ground state is the twist state.  The $\sf RR$ piece is the integral over
$\kappa(P-\kappa)<0$ and the $\sf II$ piece over $0<\kappa<P$.  Two exact
statements follow.  First, at $P=0$ only $\sf RR$ contributes,
$I^{\sf R}(0)=2\int_0^\infty d\kappa\,\kappa^2n_F(1-n_F)=\pi^2/3\beta^3$, so
\begin{equation}
  \int dx\,\langle T^{\sf R}(x)T^{\sf R}(0)\rangle^{\rm c}_\beta
  =\frac{2\pi^3}{3\beta^3}\,c_{\rm eff},\qquad
  \int dx\,\langle T^{\sf I}(x)T^{\sf I}(0)\rangle^{\rm c}_\beta=0 ,
  \label{eq:integratedRR}
\end{equation}
the second being $\int T^{\sf I}=0$.  Second, at large $P>0$,
$I^{\sf R}(P)=\frac{\pi^2P}{6\beta^2}+\frac{3\zeta(3)}{\beta^3}+O(e^{-\beta P})$
and $I^{\sf I}(P)=-\frac{P^3}{6}+\frac{\pi^2P}{6\beta^2}-\frac{3\zeta(3)}{\beta^3}
+O(e^{-\beta P})$, so that for $x\to0$ (up to a simple pole)
\begin{equation}
  \langle T^{\sf R}T^{\sf R}\rangle^{\rm c}_\beta
  \simeq-\frac{\pi^2}{6\beta^2x^2},\qquad
  \langle T^{\sf I}T^{\sf I}\rangle^{\rm c}_\beta
  \simeq\frac{c/2}{x^4}-\frac{\pi^2}{6\beta^2x^2},
  \label{eq:poles}
\end{equation}
whose sum reproduces the expansion of \eqref{eq:thermalTT}.  The
$\mathcal J$-even part has no fourth-order pole, and its double pole has a
coefficient that vanishes as $\beta\to\infty$, consistently with
\eqref{eq:RRII}. This is possible because $T^{\sf R}$ is non-local,
since $\mathcal J=(-1)^{N_c}$ flips half the modes of $\psi$, and its
short-distance behaviour is therefore state dependent.  Nevertheless the integrated
identity \eqref{eq:integratedRR} is carried entirely by the $\sf RR$ part.

The two parts can also be given in closed form. Let
\begin{equation}
  A(x)\equiv\int_0^\infty d\kappa\,\kappa\,e^{i\kappa x}\,n_F(\kappa)
  =\frac{1}{4\beta^2}\Big[\psi'\Big(\frac12-\frac{ix}{2\beta}\Big)
  -\psi'\Big(1-\frac{ix}{2\beta}\Big)\Big],
\end{equation}
with $\psi'$ the trigamma function. The integrand of \eqref{eq:IP}
factorizes in $\kappa$ and $P-\kappa$. For real $x$, understood as
$x+i0$, and with $A^*(x)=A(-x)$, one finds
\begin{equation}
  \langle T^{\sf R}(x)T^{\sf R}(0)\rangle^{\rm c}_\beta
  =-2A^*\Big(\frac1{x^2}+A\Big),\qquad
  \langle T^{\sf I}(x)T^{\sf I}(0)\rangle^{\rm c}_\beta
  =-\Big(\frac1{x^2}+A\Big)^2-A^{*2}.
  \label{eq:RRclosed}
\end{equation}
Their sum is $-(x^{-2}+2\,{\rm Re}A)^2$, which is \eqref{eq:thermalTT}
because
$x^{-2}+2\,{\rm Re}A=(\pi/\beta)^2\cosh(\pi x/\beta)/\sinh^2(\pi x/\beta)$.
Separately the two parts are not of this form. Since $A\to-1/2x^2$ for
$|x|\gg\beta$,
\begin{equation}
  \langle T^{\sf R}T^{\sf R}\rangle^{\rm c}_\beta\to\frac{1}{2x^4},\qquad
  \langle T^{\sf I}T^{\sf I}\rangle^{\rm c}_\beta\to-\frac{1}{2x^4},
  \label{eq:tails}
\end{equation}
so each decays as a power and only the sum decays exponentially. Moreover
$A$ is complex and
\begin{equation}
  \langle[T^{\sf R}(x),T^{\sf R}(0)]\rangle_\beta
  =\frac{4i\,{\rm Im}A(x)}{x^2}\neq0\qquad(x\neq0),
  \label{eq:RRcomm}
\end{equation}
so $T^{\sf R}$ does not commute with itself at non-zero separation. Both
effects disappear as $\beta\to\infty$, where $A\to0$.

\subsection{Finite-size scaling function}

We define $c(L)$ through the deformed vacuum energy \eqref{eq:vac},
\begin{equation}
  c(L)\equiv-\frac{6L}{\pi}\,E_{\rm vac}(L)
  =\frac{2}{x}\Big(1-\sqrt{1-x}\Big)=\frac{2}{1+\sqrt{1-x}},
  \qquad
  x\equiv\frac{\pi\lambda}{6L^2}=\Big(\frac{L_*}{L}\Big)^2,
  \quad L_*^2=\frac{\pi\lambda}{6},
  \label{eq:cCas}
\end{equation}
normalized so that $c(\infty)=c_{\rm eff}=1$.  Expanding it gives
\begin{equation}
  c(L)=1+\frac{\pi\lambda}{24L^2}+\frac{\pi^2\lambda^2}{288L^4}
  +\frac{5\pi^3\lambda^3}{13824L^6}+\cdots,
\end{equation}
whose first term reproduces \eqref{eq:vacshift}.  The closed form
$2/(1+\sqrt{1-x})$ makes the monotonicity manifest: $c$ increases with $x$
on $(-\infty,1]$, with $c\to0$ as $x\to-\infty$, $c(0)=1$ and $c(1)=2$.
Since $x\propto L^{-2}$, the two signs of the coupling behave differently.
For $\lambda>0$, $c(L)$ grows towards the UV, i.e.\ it decreases along
the RG flow as a $c$-theorem demands.  There is however no UV fixed point.
The function terminates at $L=L_*$ with the finite value
$c(L_*)=2=2c_{\rm eff}$ and a square-root branch point, below which
$E_{\rm vac}$ is complex.
For $\lambda<0$, $c(L)\to0$ in the UV, i.e.\ it increases along the
flow, violating monotonicity.

The thermal version uses the specific free energy.  For $\ell\to\infty$,
$\ell^{-1}\log Z\to-E_{\rm vac}(\beta)$ and the combination given in \cite{Castro-Alvaredo:2017udm} is
\begin{equation}
  \partial_\beta^2\big(-E_{\rm vac}(\beta)\big)
  =\frac{\pi}{3\beta^3}\Big(1-\frac{\pi\lambda}{6\beta^2}\Big)^{-3/2}
  \equiv\frac{\pi}{3\beta^3}\,c^{(2)}(\beta),
  \qquad
  c^{(2)}(\beta)=\Big(1-\frac{\pi\lambda}{6\beta^2}\Big)^{-3/2},
  \label{eq:c2}
\end{equation}
with the same fixed-point value and the same monotonicity pattern as
\eqref{eq:cCas}, but diverging at the branch point instead of saturating.

\subsection{Zamolodchikov's $c$-function}
\label{sec:zam}

Let $\hat\Theta$ be the trace in the conformal normalization, defined so
that conservation reads $\bar\partial T+\tfrac14\partial\hat\Theta=0$
(in terms of the canonical components, $\hat\Theta=4T_{z\bar z}$ when
$T=T_{zz}$ is normalized to $c/2z^4$).  With
\begin{equation}
  F=z^4\langle T(z)T(0)\rangle,\qquad
  G=z^3\bar z\,\langle T(z)\hat\Theta(0)\rangle,\qquad
  H=z^2\bar z^2\langle\hat\Theta(z)\hat\Theta(0)\rangle,
\end{equation}
conservation together with translation and rotation invariance of the
state gives the two equations \cite{Zamolodchikov:1986gt}
\begin{equation}
  \dot F+\tfrac14\big(\dot G-3G\big)=0,\qquad
  \dot G-G+\tfrac14\big(\dot H-2H\big)=0,\qquad
  \dot{X }\equiv\frac{d X}{d\log r^2},\quad r^2=z\bar z,
  \label{eq:conssys}
\end{equation}
from which
\begin{equation}
  C\equiv 2F-G-\frac38 H,\qquad \dot C=-\frac34\,H,
  \label{eq:Cflow}
\end{equation}
with $C=c$ at a fixed point.  No positivity enters here, since
\eqref{eq:conssys}-\eqref{eq:Cflow} hold in any theory with a local
conserved stress tensor and a translation- and rotation-invariant state,
unitary or not.

\subsection*{Normalization of the trace}
We write the Euclidean action to first order as
$S_E=S_{\rm CFT}+\mu\int d^2x\,T\bar T$ with $d^2x=d\tau\,d\sigma$.  The
first-order vacuum shift on the cylinder is then given by
\begin{equation}
  \delta E_{\rm vac}=\mu L\,\langle T\rangle_{\rm cyl}\langle\bar T\rangle_{\rm cyl}
  =\mu\,\frac{\pi^4c_{\rm eff}^2}{36L^3},
  \qquad
  \langle T\rangle_{\rm cyl}=\Big(\frac{2\pi}{L}\Big)^2\Big(h-\frac c{24}\Big)
  =-\frac{\pi^2c_{\rm eff}}{6L^2},
\end{equation}
and comparing with the vacuum shift \eqref{eq:vacshift},
$\delta E_{\rm vac}=-\lambda\pi^2c_{\rm eff}^2/144L^3$ fixes
\begin{equation}
  S_E=S_{\rm CFT}-\frac{\lambda}{4\pi^2}\int d^2x\;T\bar T+O(\lambda^2),
  \qquad \mu=-\frac{\lambda}{4\pi^2}.
  \label{eq:SEmu}
\end{equation}
The trace follows from the conservation Ward identity.  For a
perturbation $\mu\int d^2x\,\mathcal O$ by a quasi-primary of weights
$(h,h)$, the OPE $T(z)\mathcal O(w)\sim h\,\mathcal O/(z-w)^2
+\partial\mathcal O/(z-w)$ and $\bar\partial_z(z-w)^{-1}=\pi\delta^{2}(z-w)$
give $\bar\partial T=-\pi\mu(1-h)\,\partial\mathcal O$. For
$\mathcal O=T\bar T$ we have $h=2$, and the $c/2(z-w)^4$ term of the OPE integrates
to $\partial^3\bar T=0$, so
\begin{equation}
  \hat\Theta=-4\pi\mu\,T\bar T=+\frac{\lambda}{\pi}\,T(z)\bar T(\bar z)
  +O(\lambda^2).
  \label{eq:trace}
\end{equation}
This agrees with the trace relation $T_{z\bar z}=-\pi\lambda_{\rm KLM}T\bar T$
of \cite{Kraus:2018xrn} and with the flow equation
$T_{z\bar z}=-\frac{\delta\mu}{\pi}T\bar T$ of \cite{Hirano:2020ppu}, whose
couplings are $\lambda_{\rm KLM}=\mu$ and $\delta\mu=\pi^2\mu=-\lambda/4$
in our conventions.\footnote{Only the square of the coefficient in \eqref{eq:trace} enters $H$ and
$C$. The sign is fixed by conservation and shows up in $G$.}

\subsection*{Order $\lambda^2$: universality}
At separated points the two-point function of the composite $T\bar T$ in
the undeformed theory factorizes
$\langle T\bar T(z)\,T\bar T(0)\rangle_0=\langle TT\rangle\langle\bar T\bar T\rangle
=c^2/4r^8$, so
\begin{equation}
  H=\frac{\lambda^2c^2}{4\pi^2r^4}+O(\lambda^3).
  \label{eq:Hlead}
\end{equation}
Only the trace relation, factorization at separated points and the
central charge of the seed have entered.  Given \eqref{eq:Hlead}, the
system \eqref{eq:conssys} determines $F$ and $G$ at this order without
further input: by dimensional analysis the corrections scale as $r^{-4}$,
the homogeneous solutions (a constant in $F$, $G\propto r^2$) are excluded
by the infrared condition and by dimensions, and a logarithm in $G$ would
have to be sourced by one in $H$, absent at this order.  Writing
$F=c/2+a\,r^{-4}$, $G=b\,r^{-4}$, $H=h\,r^{-4}$, \eqref{eq:conssys} gives
$-2a-\tfrac54b=0$ and $-3b-h=0$, hence
\begin{equation}
  F=\frac c2+\frac{5\lambda^2c^2}{96\pi^2r^4},\qquad
  G=-\frac{\lambda^2c^2}{12\pi^2r^4},\qquad
  H=\frac{\lambda^2c^2}{4\pi^2r^4},
  \label{eq:FGH2}
\end{equation}
and
\begin{equation}
  C(r)=c+\frac{3c^2\lambda^2}{32\pi^2r^4}+O(\lambda^3)
  =-2+\frac{3\lambda^2}{8\pi^2r^4}+O(\lambda^3),
  \label{eq:cZam}
\end{equation}
Integrating the flow \eqref{eq:Cflow} from the infrared value
$C(\infty)=c$ gives the same result directly. The equation \eqref{eq:FGH2} agrees exactly
with the second-order correlators of \cite{Kraus:2018xrn} with $\lambda_{\rm KLM}=-\lambda/4\pi^2$ and $\hat\Theta=4T_{z\bar z}$.

\begin{itemize}
\item[(i)] The equation \eqref{eq:cZam} holds for the $T\bar T$ deformation of
any two-dimensional CFT, unitary or not. The correction depends on the
seed only through $c^2$ and is even in $\lambda$.  At this order the
Zamolodchikov function distinguishes neither the symplectic fermion from a
$c=2$ theory such as a free complex boson nor the two signs of the
coupling.  Here $H\ge0$ is automatic because two negative numbers
multiply (see the positivity paragraph below).

\item[(ii)] $C$ starts at $O(\lambda^2)$ whereas the Casimir function
\eqref{eq:cCas} starts at $O(\lambda)$: on the cylinder
$\langle T\bar T\rangle=\langle T\rangle\langle\bar T\rangle\neq0$, while on the
plane it vanishes.  The two agree only at the fixed point.
\item[(iii)] For the symplectic fermion the relevant state on the plane is
the $L\to\infty$ limit of the NS ground state.  Its twisted character
affects local correlators only through terms suppressed by powers of
$r/L$, because the fourth-order pole of $\langle TT\rangle$ is state
independent. The subtleties of the periodic-sector plane vacuum of remark
(iv) in Section~\ref{sec:sf} do not enter.
\item[(iv)] The unintegrated $T\bar T$ is defined only up to total
derivatives. At separated points and to this order this ambiguity does
not affect \eqref{eq:FGH2}.
\end{itemize}

\subsection*{Order $\lambda^3$}
The sign of $\lambda$ first enters at the next order.  Since
$\hat\Theta=O(\lambda)$, the $O(\lambda^3)$ term of $H$ comes from the
first-order correction to $\langle T\bar T(z)\,T\bar T(0)\rangle$.  With
\eqref{eq:SEmu} and
$\langle T(z_1)T(z_2)T(z_3)\rangle=c/z_{12}^2z_{23}^2z_{13}^2$,
\begin{equation}
  \begin{aligned}
  \delta\langle T\bar T(z)\,T\bar T(0)\rangle
  &=\frac{\lambda}{4\pi^2}\int d^2w\,
  \langle T(z)T(0)T(w)\rangle_0\langle\bar T(\bar z)\bar T(0)\bar T(\bar w)\rangle_0
  =\frac{\lambda c^2}{4\pi^2r^4}\,J(z),\\
  J(z)&=\int\frac{d^2w}{|w|^4\,|z-w|^4}.
  \end{aligned}
  \label{eq:Jdef}
\end{equation}
The integral diverges at both insertions.  Angular averaging around
$w=0$ with $|1-w/z|^{-4}\to\sum_{n\ge0}(n+1)^2|w/z|^{2n}$ and cutting out
discs of radius $a$ around $w=0$ and $w=z$ gives
\begin{equation}
  J(z)=\frac{2\pi}{a^2r^4}+\frac{16\pi}{r^6}\Big(\log\frac ra+{\rm const}\Big)
  +O(a^2).
  \label{eq:Jres}
\end{equation}
The $n=0$ term reflects $(T\bar T)(w)(T\bar T)(0)\supset4\,T\bar T(0)/|w|^4$.
It has the same $r$-dependence as the leading term and is absorbed into a
redefinition of $\lambda$.  The $n=1$ term comes from
$(T\bar T)(w)(T\bar T)(0)\supset\partial T\bar\partial\bar T(0)/|w|^2$, and its
coefficient $8\pi$ from each endpoint is regulator independent. Absorbing the
constant into a scale $\ell$ gives
\begin{equation}
  H=\frac{\lambda^2c^2}{4\pi^2r^4}\Big[1+\frac{16\lambda}{\pi r^2}
  \log\frac{r}{\ell}+O(\lambda^2)\Big].
  \label{eq:H3}
\end{equation}
Integrating \eqref{eq:Cflow} from the infrared with
$\int_x^\infty dx'\,x'^{-4}\log(x'/\ell^2)=\frac{1}{3x^3}\big(\log(x/\ell^2)+\tfrac13\big)$,
$x=r^2$ gives
\begin{equation}
  C(r)=c+\frac{3c^2\lambda^2}{32\pi^2r^4}\Big[1+\frac{32\lambda}{3\pi r^2}
  \Big(\log\frac r\ell+\frac16\Big)+O(\lambda^2)\Big].
  \label{eq:cZam3}
\end{equation}
The logarithm can be checked against the first-order four-point function
of \cite{Hirano:2020ppu} which contains the term
$\frac{4c^2\delta\mu}{\pi}\,z_{12}^{-5}\bar z_{34}^{-5}
\log\big|\tfrac{z_{13}z_{24}}{z_{14}z_{23}}\big|^2$ with
$\delta\mu=-\lambda/4$.  Setting $z_1=z$, $z_3=z+\epsilon_1$, $z_2=0$,
$z_4=\epsilon_2$, the cross-ratio becomes $|\epsilon_1\epsilon_2|^2/r^4$
and the term reduces to $\frac{4\lambda c^2}{\pi}r^{-10}\log\frac r\ell$ with
$\ell^2=|\epsilon_1\epsilon_2|$, which is precisely the logarithm in
\eqref{eq:H3}, since $\frac{\lambda c^2}{4\pi^2r^4}\cdot\frac{16\pi}{r^6}
=\frac{4\lambda c^2}{\pi r^{10}}$.  The remaining terms of the four-point
function are power divergent in the splitting. They vanish on averaging
over its direction or renormalize $\lambda$.

Equation \eqref{eq:cZam3} has two features. First, the correction
is odd in $\lambda$.  In the perturbative regime $r^2\gg|\lambda|$ with
$\ell\sim\sqrt{|\lambda|}$ the only scale available, the logarithm is
large and positive. For $\lambda>0$ the $O(\lambda^3)$ term enhances the
growth of $C$ towards short distances and for $\lambda<0$ it reduces it.
Second, the coefficient is still proportional to $c^2$, so the symplectic
fermion and a $c=2$ theory remain indistinguishable through this order.
A dependence on the sign of $c$ can first appear at $O(\lambda^4)$, where
$\langle TTTT\rangle$ contributes terms linear in $c$ and the integrated
correlators contain a $c^3$ piece.  The scale $\ell$ is scheme dependent.
For the symplectic fermion the truncated action of Section~\ref{sec:sf}
fixes the scheme, so $\ell$ could in principle be determined by a direct
Feynman-diagram computation with the single quartic vertex.

\subsection*{Positivity beyond leading order}

The non-negativity of $H$ at order $\lambda^2$ is not protected.  For the
symplectic fermion it holds because two negative numbers
$\langle TT\rangle$ and $\langle\bar T\bar T\rangle$ multiply.
Equivalently, $T\bar T$ acting on the vacuum produces only the
$\mathcal J$-even state $T^{\sf I}\bar T^{\sf I}|0\rangle$.  Nothing
guarantees this beyond leading order, since the naive inner product is
indefinite and $\hat\Theta$ is not $\mathcal J$-Hermitian once
$\lambda\neq0$.  The same question arises for unitary seeds:
\cite{Hirano:2020ppu} point out that $\langle\hat\Theta\hat\Theta\rangle$ is
expected to be positive for $|z|\gg\sqrt{|\lambda|}$ but to turn negative
at shorter distances, signalling negative-norm states and a breakdown of
reflection positivity at the scale set by the deformation.  Support
comes from the large-$N$ analysis of \cite{Haruna:2020wjw}: in the
$T\bar T$-deformed free $O(N)$ vector model, bound states of the
elementary fields appear and necessarily carry negative norm. They can be
identified with the conformal mode of an induced Liouville action whose
coefficient is proportional to $-c$.  The positivity of $H$ found above
is therefore a statement about leading order only, for unitary and
non-unitary seeds alike, and \eqref{eq:H3} cannot be used to infer the
sign of $H$ at distances of order $\sqrt{|\lambda|}$.  For the symplectic
fermion the hashed function of Section~\ref{sec:hashed} behaves
differently: its trace two-point function $H^{\sf R}$ is non-negative by
$\mathcal J_\lambda$-reflection positivity wherever the spectrum is real,
so the difference between $H$ and $H^{\sf R}$ is controlled entirely by
the $\mathcal J$-odd part of the deformation.  Moreover, since the
coefficient of the induced Liouville action in \cite{Haruna:2020wjw} is
proportional to $-c$, its sign is reversed for $c<0$.  Whether this
removes the negative-norm bound states for $N$ copies of the symplectic
fermion is open.

\subsection{Hashed $c$-function}
\label{sec:hashed}

The $c$-function of the $c_{\rm eff}$-theorem is built not from $T$ but
from its Hermitian part with respect to the physical inner product of
the deformed theory. We therefore first identify that inner product.

\subsection*{Deformed metric}
The generator \eqref{eq:G} is Hermitian in the ordinary sense, $G^\dagger=G$, since $L_p^\dagger=L_{-p}$ and the sum is symmetric under
$p\to-p$. Hence $U=e^{i\lambda G}$ is unitary with respect to the naive
inner product. It is not $\mathcal J$-unitary because the
$\mathcal J$-odd part of the generator
\begin{equation}
  G^{\sf I}=\tfrac12\big(G-\mathcal JG\mathcal J\big)
  =-\frac{i\pi}{L^2}\sum_{p\neq0}\frac1p
  \Big(L_p^{\sf R}\bar L_p^{\sf I}+L_p^{\sf I}\bar L_p^{\sf R}\Big),
\end{equation}
does not vanish. The energy-frame Hamiltonian $\tilde H=UHU^{-1}$ is a
function of the $\mathcal J$-even charges $H_\pm$ and is therefore
$\mathcal J$-Hermitian wherever its square root is real. Transported
back to the local frame, this means that $H$ is Hermitian with respect to
the deformed metric
\begin{equation}
  \mathcal J_\lambda\equiv U^\dagger\mathcal J\,U
  =\mathcal J+2i\lambda\,\mathcal J\,G^{\sf I}+O(\lambda^2),
  \qquad
  \mathcal J_\lambda H^{\dagger}\mathcal J_\lambda=H ,
  \label{eq:Jlambda}
\end{equation}
and not with respect to $\mathcal J$ itself. The deformation thus has the
same structure as the $\alpha$-vacua of \cite{Ryu:2022ffg}: a similarity
transformation that is not $\mathcal J$-unitary, compensated by a new
metric.

\subsection*{Hashed stress tensor}
The hash operation of \cite{Castro-Alvaredo:2017udm} is the adjoint defined by the biorthogonal
eigenbasis of $H$. In the present theory it is given by
\begin{equation}
  \mathcal O^{\#}=\mathcal J_\lambda\,\mathcal O^\dagger\,\mathcal J_\lambda ,
  \label{eq:hashdef}
\end{equation}
which reduces to the $\mathcal J$-adjoint of \eqref{eq:Jnorm} at
$\lambda=0$. For the Hermitian density $T$ this gives
\begin{equation}
  T^{\#}=\mathcal J\big(T+2i\lambda\,[G^{\sf I},T]\big)\mathcal J+O(\lambda^2),
  \qquad
  T^{\sf R}_\lambda\equiv\tfrac12\big(T+T^{\#}\big)
  =T^{\sf R}+i\lambda\,\mathcal J[G^{\sf I},T]\mathcal J+O(\lambda^2),
  \label{eq:Thash}
\end{equation}
and likewise for $\bar T$ and $\hat\Theta$. Since $\hat\Theta$ is already
of order $\lambda$, its hashed part is at leading order just its
$\mathcal J$-even projection and because
$\mathcal J=(-1)^{N_c+N_{\bar c}}$ acts on both chiralities,
\begin{equation}
  \hat\Theta^{\sf R}=\frac{\lambda}{\pi}
  \big(T^{\sf R}\bar T^{\sf R}+T^{\sf I}\bar T^{\sf I}\big),
  \qquad
  \hat\Theta^{\sf I}=\frac{\lambda}{\pi}
  \big(T^{\sf R}\bar T^{\sf I}+T^{\sf I}\bar T^{\sf R}\big).
  \label{eq:Thetasplit}
\end{equation}

\subsection*{The function}
Following \cite{Castro-Alvaredo:2017udm} we define, in the deformed vacuum,
\begin{equation}
  F^{\sf R}=z^4\langle T^{\sf R}_\lambda T^{\sf R}_\lambda\rangle_{\mathcal J},\qquad
  G^{\sf R}=z^3\bar z\langle T^{\sf R}_\lambda\hat\Theta^{\sf R}_\lambda\rangle_{\mathcal J},\qquad
  H^{\sf R}=z^2\bar z^2\langle\hat\Theta^{\sf R}_\lambda\hat\Theta^{\sf R}_\lambda\rangle_{\mathcal J},
\end{equation}
and $C^{\sf R}\equiv2F^{\sf R}-G^{\sf R}-\tfrac38H^{\sf R}$. Conjugation by
$\mathcal J_\lambda$ preserves the conservation equations, so the hashed
functions obey the same flow equation as the unhashed ones,
\begin{equation}
  \frac{dC^{\sf R}}{d\log r^2}=-\frac34\,H^{\sf R},
\end{equation}
and now $H^{\sf R}\geq0$ by $\mathcal J_\lambda$-reflection positivity whenever the
spectrum is real.

At leading order the deformed vacuum and $\mathcal J_\lambda$ may be
replaced by the undeformed ones. From \eqref{eq:RRII} the $\sf RR$
correlators vanish, so of the four terms in
$\langle\hat\Theta^{\sf R}\hat\Theta^{\sf R}\rangle$ only the one built from
$T^{\sf I}\bar T^{\sf I}$ survives,
\begin{equation}
  H^{\sf R}=\frac{\lambda^2}{\pi^2}\,r^4\,
  \langle T^{\sf I}T^{\sf I}\rangle\langle\bar T^{\sf I}\bar T^{\sf I}\rangle
  =\frac{\lambda^2c^2}{4\pi^2r^4}+O(\lambda^3)=H ,
\end{equation}
manifestly non-negative. The fixed-point value, however, is different.
$2F^{\sf R}$ vanishes at $\lambda=0$ because the $\sf RR$ correlator \eqref{eq:RRII} does, and any
$O(\lambda^2)$ correction to the dimensionless $F^{\sf R}$ is proportional
to $\lambda^2/r^4$. Hence
\begin{equation}
  C^{\sf R}(r)=\frac{3c^2\lambda^2}{32\pi^2r^4}+O(\lambda^3)
  =\frac{3\lambda^2}{8\pi^2r^4}+O(\lambda^3).
  \label{eq:cHashed}
\end{equation}

It is remarked in \cite{Castro-Alvaredo:2017udm} that other choices of the hashed correlator, such as
$z^4\langle\tau^{\#}\tau\rangle$, lead to the same result. In the present model they do not.
With $F^{\#}=z^4\langle T^{\#}T\rangle$ and
$H^{\#}=r^4\langle\hat\Theta^{\#}\hat\Theta\rangle$, equation
\eqref{eq:RRII} gives $F^{\#}\to-c/2$ at the fixed point and $H^{\#}=H$,
so that
\begin{equation}
  C^{\#}(r)=|c|+\frac{3c^2\lambda^2}{32\pi^2r^4}+O(\lambda^3)
  =2+\frac{3\lambda^2}{8\pi^2r^4}+O(\lambda^3).
  \label{eq:cSharp}
\end{equation}
The three functions $C$,
$C^{\sf R}$ and $C^{\#}$ have the same $H$ and obey the same flow
equation, and they differ only by their fixed-point constants $c$, $0$ and
$-c$. Writing $C^{\sf RR}$ and $C^{\sf II}$ for the functions built from the
$\mathcal J$-even and $\mathcal J$-odd parts of $T$ and $\hat\Theta$ alone,
one has $C=C^{\sf RR}+C^{\sf II}$ and $C^{\#}=C^{\sf RR}-C^{\sf II}$ with
$C^{\sf RR}=C^{\sf R}=3c^2\lambda^2/32\pi^2r^4$ and $C^{\sf II}=c$: the whole
of $H$ sits in the even sector because
$\hat\Theta^{\sf R}\supset T^{\sf I}\bar T^{\sf I}$ and the whole central term
sits in the odd sector. The
two hashed functions are non-negative and decrease along the flow, as
the $c_{\rm eff}$-theorem requires, but neither equals $c_{\rm eff}=1$ at
the fixed point. Beyond this order $H$ and $H^{\sf R}$ separate, since the
first-order correction to $\langle\hat\Theta^{\sf R}\hat\Theta^{\sf R}\rangle$
involves $G^{\sf I}$ through \eqref{eq:Thash}. Then $H^{\sf R}$ remains
non-negative while $H$ need not.

\subsection{Comparison with the $c_{\rm eff}$-theorem}
\label{sec:cdr}

The authors of \cite{Castro-Alvaredo:2017udm} prove a $c$-theorem for theories which
are not unitary in the ordinary sense but admit a positive inner product
in which the Hamiltonian is diagonalizable with a real spectrum. Under
the assumptions of Poincar\'e invariance, locality, a spectrum bounded
from below and a $\mathcal{PT}$-invariant stress tensor, they construct a
function $c_{\rm eff}(s)$ which is non-negative and decreases along the
flow, and they argue that at a fixed point it equals $c_{\rm eff}=c-24\Delta$, with $\Delta$ the lowest holomorphic weight.
The symplectic fermion realizes this structure explicitly and allows
each step to be checked.
Their framework maps onto ours in four points.
\begin{itemize}
\item The biorthogonal basis is the double-bracket basis
\eqref{eq:doublebracket}, $\langle L_n|=\langle n|\mathcal J$, and the hash
operation defined by
$\langle L_m|\mathcal O^{\#}|R_n\rangle=\langle L_n|\mathcal O|R_m\rangle^{*}$
is the $\mathcal J$-adjoint, equation \eqref{eq:hashdef}.
\item Their reflection positivity is the positivity of the
$\mathcal J$-norm and their requirement $H^{\#}=H$, $P^{\#}=P$ is the
$\mathcal J$-Hermiticity of $L_0$ and $\bar L_0$.
\item Their observation that the hashed local density is in general
non-local and differs from the density, although their integrals agree,
is realized by $T^{\#}=T^{\sf R}-T^{\sf I}$ with $\int T^{\sf I}=0$.
\item The hash is defined through the Hamiltonian on the line and the
line quantization is the large-$L$ limit of the cylinder quantization
whose oscillators are the plane modes. The $\mathcal J$ of
\eqref{eq:Jsplit} is therefore their hash for zero-temperature plane
correlators with no further qualification.
\end{itemize}

\subsection*{Fixed-point value}
The authors of \cite{Castro-Alvaredo:2017udm} identify the fixed-point value of their function in three steps,
which Section~\ref{sec:free} allows us to test one by one.
\begin{enumerate}
\item[(a)] The second $\beta$-derivative of the specific free energy
equals $\int dx\,\langle\tau^{\sf R}\tau^{\sf R}\rangle^{\rm c}_\beta$ and is
proportional to $c_{\rm eff}/\beta^3$. This also holds here: it is
\eqref{eq:integratedRR}, carried entirely by the $\mathcal J$-even part.
\item[(b)] The Kubo-Martin-Schwinger relation, the exchange symmetry
$\langle\tau^{\sf R}(z)\tau^{\sf R}(z')\rangle_\beta
=\langle\tau^{\sf R}(z')\tau^{\sf R}(z)\rangle_\beta$, exponential decay at
large distance and the assumption that the only singularity of the thermal
correlator is the zero-temperature fourth-order pole $Az^{-4}$ force
$\langle\tau^{\sf R}\tau^{\sf R}\rangle_\beta\propto A\sinh^{-4}$. Of these
only the first holds here. By \eqref{eq:RRclosed} the thermal $\sf RR$
correlator has no fourth-order pole, only a double pole with the
temperature-dependent coefficient $-\pi^2/6\beta^2$. It is not symmetric
under exchange, \eqref{eq:RRcomm}, so the Kubo-Martin-Schwinger relation
does not make it periodic and it decays as a power \eqref{eq:tails}. The
exchange symmetry is derived in \cite{Castro-Alvaredo:2017udm} by treating
the two operator orderings as boundary values of a single function that is
analytic on the real axis away from the origin. For the non-local
$\tau^{\sf R}$ they are two different functions and their difference
depends on the temperature and vanishes only as $\beta\to\infty$.
\item[(c)] Hence $A\propto c_{\rm eff}$. This does not follow. For the
symplectic fermion the fixed-point value is $0$ with
$\tau^{\sf R}\tau^{\sf R}$ and $|c|=2$ with $\tau^{\#}\tau$, equations
\eqref{eq:cHashed} and \eqref{eq:cSharp}, while the Virasoro $C$ sits at
$c=-2$.
\end{enumerate}
The quantities that do see $c_{\rm eff}=1$ are the Casimir energy, the
free energy and the entanglement entropy. The integrated thermal identity
of the theorem is correct, but it does not determine the plane two-point
function of a non-local operator: the fourth-order pole $c/2$ is carried
by the $\mathcal J$-odd part of the stress tensor, which integrates to
zero. The model thus answers in one case the question left open in \cite{Castro-Alvaredo:2017udm}, namely how
$\tau$, $\tau^{\#}$ and the ground state are related to Virasoro data. The answer is not the $(-1)^{N_c}$ projection.

The hash depends on the choice of positive metric, which the Hamiltonian
alone does not fix \cite{Mostafazadeh:2008pw}. If $\rho$ is positive and
$\mathcal J$-Hermitian and commutes with $H$ and $P$, then $\mathcal J\rho$
is an equally good metric. The global $Sp(2)$ symmetry provides such a
family, $\rho=e^{2\epsilon(J^+-J^-)}$ with the generators \eqref{eq:sl2gen}.
Since $S=e^{\epsilon(J^+-J^-)}$ commutes with the Virasoro algebra and
leaves the vacuum and the thermal state invariant, the even part of the
stress tensor becomes $S^{-1}T^{\sf R}S$ and its correlators are those of
$T^{\sf R}$. The fixed-point values found above are therefore the same for
every metric related to $\mathcal J$ by the global symmetry. Metrics for
which $\rho$ commutes with $H$ and $P$ but not with the Virasoro algebra
are not covered by this argument.

\subsection*{Monotonicity and reality}
The theorem requires a real spectrum and the existence of both limits of
the flow. From \eqref{eq:spectrum} the deformed energy is complex when
\begin{equation}
  \frac{\lambda E^{(0)}}{L}<-1-\frac{\lambda^2P^2}{4L^2} .
\end{equation}
For $\lambda<0$ this happens for every state with energy density above
$1/|\lambda|$, so reality is broken in the ultraviolet part of the
spectrum and the theorem does not apply. This is consistent with the
Casimir function increasing along the flow for $\lambda<0$. Beyond
perturbation theory the spectral representations of $H$ and $H^{\sf R}$ are
then no longer under control.

For $\lambda>0$ the spectrum on the line is real and the Casimir
function \eqref{eq:cCas}, the Zamolodchikov function \eqref{eq:cZam} and
the hashed function \eqref{eq:cHashed} all decrease along the flow, as
the theorem requires. The ultraviolet limit, however, does not exist.
The first terminates at a branch point and the other two grow like
$r^{-4}$. The $T\bar T$ deformation falls outside the assumptions of the theorem at the
ultraviolet end through non-locality, not through non-unitarity. In the
same spirit, the $\mathcal J$-structure guarantees reality of the
spectrum only where the square root in \eqref{eq:spectrum} is real and
the statement to that effect below \eqref{eq:spectrumE} should be read
with this qualification.

\section{$\alpha$-vacua under the $T\bar T$ deformation}
\label{sec:alpha}

The $\alpha$-vacua of \cite{Ryu:2022ffg} are a family of
$sl(2,\mathbb R)$-invariant states of the free symplectic fermion, labelled by
real parameters $\alpha_n$ with $n\in\mathbb N+\tfrac12$. In these states the
Hamiltonian is not $\mathcal J$-Hermitian with respect to the natural inner
product of the rotated oscillators, yet its spectrum is real. The $T\bar T$
deformation of Section~\ref{sec:sf} is a similarity transformation of the same
type, compensated by the deformed metric $\mathcal J_\lambda$ of
Section~\ref{sec:hashed}. This section asks how the two structures combine.
The oscillator algebra, the $sl(2,\mathbb R)$ symmetry and the entanglement
structure of the $\alpha$-vacua survive the deformation, while their dynamics
and local correlators change. We first review the undeformed $\alpha$-vacua
and then define the deformed ones.

\subsection{Undeformed $\alpha$-vacua}
\label{sec:alpha-free}

For each chirality the Bogoliubov generator and the rotated oscillators
are given by
\begin{equation}
  \begin{aligned}
  \mathcal G_\alpha&=i\sum_{n>0}\frac{\alpha_n}{n}\big(b_{-n}c_{-n}+b_nc_n\big),\\
  \tilde b_n&=e^{-i\mathcal G_\alpha}b_n e^{i\mathcal G_\alpha}
  =\cosh\alpha_n\,b_n-\sinh\alpha_n\,c_{-n},
  \qquad
  \tilde c_n=-\sinh\alpha_n\,b_{-n}+\cosh\alpha_n\,c_n ,
  \end{aligned}
  \label{eq:Galpha}
\end{equation}
with the same relations for the barred sector and parameters
$\bar\alpha_n$.  The generator $\mathcal G_\alpha$ is Hermitian but
$\mathcal J$-odd, $\mathcal J\mathcal G_\alpha\mathcal J=\mathcal G_{-\alpha}$,
so $e^{-i\mathcal G_\alpha}$ is unitary but not $\mathcal J$-unitary.  The
$\alpha$-vacuum and its $\mathcal J$-dual bra are
\begin{equation}
  \begin{aligned}
  |\alpha\rangle\!\rangle&=\frac{e^{-i\mathcal G_\alpha}}{\sqrt{\mathcal N}}|0\rangle
  =\prod_{n>0}\frac{\cosh\alpha_n+\sinh\alpha_n\,\tfrac1n b_{-n}c_{-n}}
  {\sqrt{\cosh2\alpha_n}}\,|0\rangle,\\
  \langle\!\langle\alpha|&=\frac{1}{\sqrt{\mathcal N}}\langle0|e^{-i\mathcal G_\alpha}
  =\langle0|\prod_{n>0}\frac{\cosh\alpha_n+\sinh\alpha_n\,\tfrac1n b_nc_n}
  {\sqrt{\cosh2\alpha_n}},
  \end{aligned}
  \label{eq:alphastate}
\end{equation}
where $\mathcal N=\prod_n\cosh2\alpha_n$. The state is normalized to
$\langle\!\langle\alpha|\alpha\rangle\!\rangle=1$ and satisfies
$\mathcal J|\alpha\rangle\!\rangle=|{-\alpha}\rangle\!\rangle$. It is
normalizable if and only if $\sum_n\alpha_n^2<\infty$. Constant $\alpha_n=\alpha$,
the case closest to the de Sitter $\alpha$-vacua, lies outside the Fock
space. With
\begin{equation}
  s_n\equiv\frac{\sinh^2\alpha_n}{\cosh2\alpha_n},\qquad
  t_n\equiv\tanh2\alpha_n,\qquad t_n^2=4s_n(1-s_n),
  \label{eq:st}
\end{equation}
the non-vanishing $\mathcal J$-expectation values of oscillator bilinears
are given by
\begin{equation}
  \langle\!\langle b_{-n}b_n\rangle\!\rangle_\alpha=n\,s_n,\qquad
  \langle\!\langle c_{-n}c_n\rangle\!\rangle_\alpha=-n\,s_n,\qquad
  \langle\!\langle b_{-n}c_{-n}\rangle\!\rangle_\alpha
  =-\langle\!\langle c_nb_n\rangle\!\rangle_\alpha=\frac{n}{2}\,t_n .
  \label{eq:bilinears}
\end{equation}
The first two are the occupation numbers of the $b$ and $c$ towers, both
positive in the $\mathcal J$-norm. The last two are the pair, or squeezing,
correlations.  Since $L_{-2m}\supset b_{-m}c_{-m}$ and
$L_{2m}\supset c_mb_m$ are the only terms of $L_{p\neq0}$ with a
non-vanishing expectation value,
\begin{equation}
  \langle\!\langle L_0\rangle\!\rangle_\alpha=h_\alpha\equiv-\frac18+\sum_{n>0}2n\,s_n,
  \qquad
  \langle\!\langle L_{\mp2m}\rangle\!\rangle_\alpha=\pm\frac m2\,t_m,
  \qquad
  \langle\!\langle L_{p}\rangle\!\rangle_\alpha=0\ \ (p\neq0,\pm2m),
  \label{eq:Lalpha}
\end{equation}
so that the $\alpha$-vacuum one-point function of the stress tensor is
\begin{equation}
  \langle\!\langle T(z)\rangle\!\rangle_\alpha=\frac{h_\alpha}{z^2}
  -\sum_{m>0}\frac{m\,t_m}{2}\big(z^{-2m-2}-z^{2m-2}\big),
  \label{eq:Talpha}
\end{equation}
and the two-point function of the weight-one fields is
\begin{equation}
  \langle\!\langle\partial\bar\psi(z)\partial\psi(w)\rangle\!\rangle_\alpha
  =\frac{1}{4\pi zw}\sum_{n>0}n\Big[(1-s_n)\Big(\frac wz\Big)^n
  -s_n\Big(\frac zw\Big)^n
  -\frac{t_n}{2}\Big((zw)^n-(zw)^{-n}\Big)\Big].
  \label{eq:2ptalpha}
\end{equation}
The occupation terms in \eqref{eq:2ptalpha} were obtained in
\cite{Ryu:2022ffg}, but the pair terms were not included there. For
$n$-independent parameters $\alpha_n=\alpha$, the pair terms reduce to
\begin{equation}
  -\frac{t}{2}\sum_{n>0}n\Big[(zw)^n-(zw)^{-n}\Big],
\end{equation}
and the two series, which converge for $|zw|<1$ and $|zw|>1$
respectively, continue analytically to the same function so that they
cancel under the continuation across $|zw|=1$ used in \cite{Ryu:2022ffg}.
The occupation terms continue in the same way to $(1-2s)=1/\cosh2\alpha$
times the vacuum correlator \eqref{eq:SFprop}. Within this continuation the
$\mathcal J$-norm correlator therefore depends on a constant $\alpha$ only
through its normalization, and the conclusion of \cite{Ryu:2022ffg} that it
has no singularity at $zw=1$ is unaffected. For
$n$-dependent $\alpha_n$, which is the normalizable case, no such
cancellation occurs and the pair terms are part of the correlator.

The one-point function \eqref{eq:Talpha} and the two-point function \eqref{eq:2ptalpha} have two consequences. The first concerns Hermiticity. The pair terms are the
expectation values of $T^{\sf I}$, which is anti-Hermitian in the
$\mathcal J$-inner product. On the Lorentzian cylinder at $t=0$ one has
$zw=e^{-2\pi i(\sigma_1+\sigma_2)/L}$ and the pair contribution to
\eqref{eq:Talpha} becomes
\begin{equation}
  \langle\!\langle T^{\sf I}_{\rm cyl}(\sigma)\rangle\!\rangle_\alpha
  \propto i\sum_{m>0}m\,t_m\,\sin\frac{4\pi m\sigma}{L},
\end{equation}
purely imaginary and oscillating in position while the total energy
$\langle\!\langle H\rangle\!\rangle_\alpha$ is real because $T^{\sf I}$
integrates to zero. The $\alpha$-vacua thus make visible the
non-$\mathcal J$-Hermiticity of the local energy density identified in
Section~\ref{sec:free}. In these states the local density has a complex
expectation value even though every energy eigenvalue is real.

The second concerns the thermal interpretation. Tracing out the $c$
tower gives a reduced density matrix of the $\alpha$-vacuum on the $b$ Fock
space that is a product over modes,
\begin{equation}
  \rho_b=\bigotimes_{n>0}\Big[(1-s_n)\,|0\rangle\langle0|
  +\frac{s_n}{n}\,b_{-n}|0\rangle\langle0|b_n\Big],
  \label{eq:rhob}
\end{equation}
which is thermal $\rho_b\propto e^{-\beta H_b}$ with $H_b=\frac{2\pi}{L}\sum_{n>0}b_{-n}b_n$, precisely when
\begin{equation}
  \tanh\alpha_n=e^{-\beta\omega_n/2}
  \qquad\Longleftrightarrow\qquad
  s_n=n_F(\omega_n)=\frac{1}{e^{\beta\omega_n}+1},\quad
  \frac{t_n^2}{4}=n_F(1-n_F).
  \label{eq:TFDchoice}
\end{equation}
With this choice the $\alpha$-vacuum is the thermofield double of the
free symplectic fermion at temperature $1/\beta$, the $b$ and $c$ towers
playing the role of the two copies and
$\langle\!\langle L_0\rangle\!\rangle_\alpha+\tfrac18=\sum_n2n\,n_F(\omega_n)$
is the free thermal energy. We refer to \eqref{eq:TFDchoice} as the
thermofield choice below.

Finally, the $sl(2,\mathbb R)$ symmetry of the $\alpha$-vacua is a global
symmetry of the local theory. The generators
\begin{equation}
  J^0=\sum_{n>0}\frac{1}{2n}\big(b_{-n}b_n+c_{-n}c_n\big),\qquad
  J^\pm=\pm\sum_{n>0}\frac1n\,b_{\mp n}c_{\pm n},
  \label{eq:sl2gen}
\end{equation}
act on the oscillators as
\begin{equation}
  J^+:\ \Gamma_n\to\Gamma_n-\epsilon\,\tilde\Gamma_n,\qquad
  J^-:\ \tilde\Gamma_n\to\tilde\Gamma_n-\epsilon\,\Gamma_n,
\end{equation}
uniformly in $n$. This is the $Sp(2)\simeq SL(2,\mathbb R)$ rotation of
the doublet $(\psi,\bar\psi)$ that leaves the action \eqref{eq:SFaction}
invariant. Since $L_p=\sum_k:\tilde\Gamma_k\Gamma_{p-k}:$ and the
bilinear $\sum_k:\tilde\Gamma_k\tilde\Gamma_{p-k}:$ vanishes by
antisymmetry, the generators commute with the full Virasoro algebra,
\begin{equation}
  [J^{0,\pm},L_p]=[J^{0,\pm},\bar L_p]=0\qquad\text{for all }p,
  \label{eq:sl2vir}
\end{equation}
and not only with $L_0$ and $\bar L_0$. This is why the
symmetry survives the deformation without any dressing.

\subsection{Deformed $\alpha$-vacua}
\label{sec:alpha-def}

The deformed theory on the circle has the same Fock space, the same
oscillator algebra \eqref{eq:oscalg} for the dressed oscillators
$\mathcal B_n=U^\dagger b_nU$, $\mathcal C_n=U^\dagger c_nU$ (and barred),
the metric $\mathcal J_\lambda=U^\dagger\mathcal JU$, and a Hamiltonian and
momentum which are functions of the dressed $L_0,\bar L_0$ only as described in \eqref{eq:spectrum}.  We define the deformed $\alpha$-vacuum as the
Bogoliubov rotation of the dressed oscillators by
\begin{equation}
  |\alpha\rangle\!\rangle_\lambda\equiv U^\dagger|\alpha\rangle\!\rangle
  =\frac{e^{-i\mathcal G_\alpha[\mathcal B,\mathcal C]}}{\sqrt{\mathcal N}}\,|0\rangle_\lambda,
  \qquad
  {}_\lambda\langle\!\langle\alpha|=\langle\!\langle\alpha|\,U,
  \qquad |0\rangle_\lambda=U^\dagger|0\rangle,
  \label{eq:alphadef}
\end{equation}
with the bra being $\mathcal J_\lambda$-dual. Every property found in
\cite{Ryu:2022ffg} carries over algebraically, because $U$ is unitary and
$\mathcal J_\lambda$ is the conjugate of $\mathcal J$. The state
$|\alpha\rangle\!\rangle_\lambda$ is annihilated by
$U^\dagger\tilde b_nU$, $U^\dagger\tilde c_nU$ ($n>0$). It has
$\mathcal J_\lambda$-norm one with the same $\mathcal N=\prod\cosh2\alpha_n$,
$\mathcal J_\lambda|\alpha\rangle\!\rangle_\lambda=|{-\alpha}\rangle\!\rangle_\lambda$ and is an entangled state of the dressed $b$ and $c$ Fock
spaces with the reduced density matrix \eqref{eq:rhob}. The matrix of $H_\lambda$ in the basis of the rotated oscillators is
the function \eqref{eq:spectrum} of the matrix of $L_0$ in that basis,
which is not Hermitian with respect to the metric of the rotated
oscillators \cite{Ryu:2022ffg} but has the same real eigenvalues, so
$H_\lambda$ has real eigenvalues wherever the square root is real.  The $sl(2,\mathbb R)$ invariance is
exact and needs no dressing. The commutators \eqref{eq:sl2vir} imply
$[J^{0,\pm},G]=0$, hence $UJ^{0,\pm}U^\dagger=J^{0,\pm}$ and $[J^{0,\pm},H_\lambda]=[J^{0,\pm},P]=0$.
The $T\bar T$ deformation preserves the global $Sp(2)$ symmetry because it is built from
the stress tensor, and $J^{0,\pm}|\alpha\rangle\!\rangle_\lambda=0$.

One could instead rotate the local-frame oscillators
$e^{-i\mathcal G_\alpha[b,c]}|0\rangle_\lambda$.  The two differ at $O(\lambda)$
by $i\lambda[\mathcal G_\alpha,G]\neq0$, and the second choice has none of
the properties above. It is not annihilated by any Bogoliubov rotation of
the operators that diagonalize $H_\lambda$, and its reduced density matrix
is not of the form \eqref{eq:rhob}. We therefore use \eqref{eq:alphadef}.

\subsection{Energy, time evolution and reality}

The $\alpha$-vacuum is not an eigenstate of $H$ at any $\lambda$. It is a
superposition over levels, in which the component with excited pairs $\{n_i\}$,
$\{\bar n_j\}$ has $L_0-h=N=2\sum n_i$, $\bar L_0-h=\bar N=2\sum\bar n_j$
and weight $\prod_i s_{n_i}\prod_j\bar s_{\bar n_j}\prod_{\rm rest}(1-s)(1-\bar s)$.
In the free theory the time evolution factorizes over modes and
$e^{-iH_0t}|\alpha\rangle\!\rangle$ is again an $\alpha$-vacuum with complex
parameters
\begin{equation}
  \tanh\alpha_n(t)=e^{-2i\omega_nt}\tanh\alpha_n .
\end{equation}
In the
deformed theory each component acquires the phase
$e^{-iE_\lambda(N,\bar N)t}$ with $E_\lambda$ of \eqref{eq:spectrum}, which
is not additive over modes. The state therefore leaves the Bogoliubov family. The
deformed $\alpha$-vacua are not closed under time evolution, and
$e^{-iH_\lambda t}|\alpha\rangle\!\rangle_\lambda$ is a non-Gaussian state
for any $\lambda\neq0$.  For the same reason the family no longer contains
a purification of the deformed thermal state: $e^{-\beta H_\lambda}$ does
not factorize over modes whereas every $\alpha$-vacuum does.

The energy is the $\mathcal J_\lambda$-expectation of the
$\mathcal J$-Hermitian $\tilde H$ and is real. Expanding
\eqref{eq:spectrum} to second order,
\begin{equation}
  \tilde H=H_++H_--\frac{\lambda}{L}H_+H_-
  +\frac{\lambda^2}{2L^2}\,(H_++H_-)\,H_+H_-+O(\lambda^3),
\end{equation}
and using that the state is a product over the two chiralities gives
\begin{equation}
  E_\alpha(\lambda)=\langle H_+\rangle+\langle H_-\rangle
  -\frac{\lambda}{L}\langle H_+\rangle\langle H_-\rangle
  +\frac{\lambda^2}{2L^2}\Big(\langle H_+^2\rangle\langle H_-\rangle
  +\langle H_+\rangle\langle H_-^2\rangle\Big)+O(\lambda^3),
  \label{eq:Ealpha}
\end{equation}
with
\begin{equation}
  \langle H_+\rangle_\alpha=\frac{2\pi}{L}\Big(h_\alpha-\frac{c}{24}\Big)
  =\frac{2\pi}{L}\Big(\sum_{n>0}2n\,s_n-\frac1{24}\Big),
  \qquad
  \langle H_+^2\rangle_\alpha-\langle H_+\rangle_\alpha^2
  =\Big(\frac{2\pi}{L}\Big)^2\sum_{n>0}n^2t_n^2 ,
  \label{eq:Hmoments}
\end{equation}
and the same for $H_-$ with $\bar\alpha$.  At first order the energy
flows like that of an eigenstate with $H_\pm$ replaced by their
expectation values. At second order it does not, and the difference is
\begin{equation}
  \frac{\lambda^2}{2L^2}\Big[{\rm Var}(H_+)\,\langle H_-\rangle
  +\langle H_+\rangle\,{\rm Var}(H_-)\Big].
\end{equation}
For the thermofield choice ${\rm Var}(H_+)=(2\pi/L)^2\sum4n^2n_F(1-n_F)$
is the thermal energy fluctuation i.e. the specific heat: the $T\bar T$
flow of the $\alpha$-vacuum energy departs from the universal formula by
a term proportional to the specific heat of the free theory.

Reality of the spectrum on which the state has support follows from
\eqref{eq:spectrum} component by component.  A purely chiral
$\alpha$-vacuum ($\bar\alpha=0$) has support on states with
$E^{(0)}=\frac{2\pi}{L}(N-\frac1{12})$ and $P=\frac{2\pi}{L}N$, hence
$E^{(0)2}<P^2$ for every $N\geq1$: all its components except the vacuum
one have real energy for either sign of $\lambda$ and any $L$, and the
vacuum component is real for $L>L_*$.  A non-chiral $\alpha$-vacuum has
components with $N,\bar N\geq1$, for which
$E^{(0)2}-P^2=\frac{4\pi^2}{L^2}\big(4N\bar N-\frac{N+\bar N}{6}+\frac1{144}\big)>0$.
For $\lambda<0$ those with $E^{(0)}\gtrsim L/|\lambda|$ have complex
energy, so the deformed state contains exponentially growing components.
Their weight is suppressed only by the tail of the $s_n$, e.g.\ by
$e^{-\beta E^{(0)}}$ for the thermofield choice and never vanishes. For
$\lambda<0$ the non-chiral $\alpha$-vacua are therefore dynamically unstable. This is the
state-level counterpart of the loss of reality discussed in
Section~\ref{sec:cdr}.  For $\lambda>0$ all components are real for
$L>L_*$.

\subsection{Local correlators at first order}

Correlators of local fields in the deformed $\alpha$-vacuum are, by
\eqref{eq:alphadef}, correlators of the dressed fields in the undeformed
$\alpha$-vacuum ${}_\lambda\langle\!\langle\alpha|\mathcal O|\alpha\rangle\!\rangle_\lambda
=\langle\!\langle\alpha|U\mathcal OU^\dagger|\alpha\rangle\!\rangle$ and
$U\mathcal OU^\dagger=\mathcal O+i\lambda[G,\mathcal O]+O(\lambda^2)$ with the
generator \eqref{eq:G}.  For a holomorphic $\mathcal O$ the commutator
\begin{equation}
i[G,\mathcal O]=\frac{\pi}{L^2}\sum_{p\neq0}\frac1p\,[L_p,\mathcal O]\,\bar L_p
\end{equation}
is linear in the antiholomorphic Virasoro modes, and since the state is a
product over chiralities, $\bar L_p$ can be replaced by its expectation
value \eqref{eq:Lalpha} in the barred $\alpha$-vacuum.  Only $p=\mp2m$
contribute, and the first-order correction is an infinitesimal conformal
transformation of the holomorphic sector,
\begin{equation}
  \delta_\lambda\,\langle\!\langle\mathcal O\rangle\!\rangle_{\alpha\bar\alpha}
  =\lambda\,\langle\!\langle\,[\,Q_{\bar\alpha},\mathcal O\,]\,\rangle\!\rangle_\alpha,
  \qquad
  Q_{\bar\alpha}=-\frac{\pi}{4L^2}\sum_{m>0}\bar t_m\big(L_{2m}+L_{-2m}\big),
  \qquad \bar t_m=\tanh2\bar\alpha_m .
  \label{eq:Qeff}
\end{equation}
Equivalently, with $\epsilon(z)\equiv-\frac{\pi}{4L^2}\sum_{m>0}\bar t_m
\big(z^{2m+1}+z^{1-2m}\big)$, the correlators of primaries of weight $h_i$
and of $T$ change by
\begin{equation}
  \delta_\lambda\langle\!\langle\textstyle\prod_i\phi_i(z_i)\rangle\!\rangle
  =\lambda\sum_i\big(\epsilon(z_i)\partial_{z_i}+h_i\,\epsilon'(z_i)\big)
  \langle\!\langle\textstyle\prod_i\phi_i(z_i)\rangle\!\rangle_\alpha,
  \qquad
  \delta_\lambda T=\lambda\Big(\epsilon\,\partial T+2\epsilon' T+\frac{c}{12}\epsilon'''\Big),
  \label{eq:confshift}
\end{equation}
and the mirror statement holds for antiholomorphic fields with
$\alpha\leftrightarrow\bar\alpha$ and $L_p\to\bar L_p$.  Applied to
\eqref{eq:2ptalpha} with $h_1=h_2=1$ this gives the first-order deformed
two-point function in closed form.

Equation \eqref{eq:confshift} holds for fields on the slice $t=0$, i.e.\
$|z_i|=1$. At other times two things change. The fields evolve with
$\tilde H$ rather than $H_0$, and for a holomorphic field
$[\tilde H,\mathcal O]=\big(1-\frac{\lambda}{L}H_-\big)[H_+,\mathcal O]$. In
addition $G$ does not commute with $H_0$, so that at time $t$ the term
$[L_p,\mathcal O]\bar L_p$ in $i[G,\mathcal O]$ carries the phase
$e^{-4\pi ipt/L}$. At first order the two effects combine into a
reparametrization of the slice at time $t$,
\begin{equation}
  \sigma\to\sigma+\lambda\,\xi(\sigma,t),\qquad
  \xi=\frac{t}{L}\langle H_-\rangle_{\bar\alpha}
  -\frac{i}{4L}\sum_{m>0}\bar t_m\cos\frac{4\pi m(\sigma+t)}{L},
  \label{eq:xi}
\end{equation}
under which a holomorphic primary of weight $h$ changes by
$\lambda(\xi\partial_\sigma+h\,\partial_\sigma\xi)$ and $T$ in addition by
its Schwarzian term. At $t=0$ this is \eqref{eq:confshift}. The second
term of $\xi$ depends on $\sigma+t$ only, and the first changes the
propagation velocity of the holomorphic fields to
\begin{equation}
  v_{\bar\alpha}=1-\frac{\lambda}{L}\langle H_-\rangle_{\bar\alpha},\qquad
  \langle H_-\rangle_{\bar\alpha}
  =\frac{2\pi}{L}\Big(\sum_{n>0}2n\,\bar s_n-\frac1{24}\Big).
  \label{eq:valpha}
\end{equation}
Five consequences follow.
\begin{itemize}
\item[(i)] The oscillating part of $\xi$ vanishes in the vacuum and for a
chiral $\alpha$-vacuum ($\bar\alpha=0$): holomorphic correlators in a chiral
$\alpha$-vacuum are corrected at $O(\lambda)$ only through the velocity,
which takes its vacuum value $v=1+\pi\lambda/12L^2$.  The oscillating part is odd under
$\bar\alpha\to-\bar\alpha$, consistently with
$\mathcal J_\lambda|\alpha,\bar\alpha\rangle\!\rangle_\lambda=|{-\alpha},{-\bar\alpha}\rangle\!\rangle_\lambda$.

\item[(ii)] The profile of the reparametrization is set by the pair
correlations $\bar t_m$ of the opposite chirality, i.e.\ by the
$\mathcal J$-odd part $\bar T^{\sf I}$ whose expectation value is what
\eqref{eq:Lalpha} measures. The occupation numbers $\bar s_m$ enter only
through the velocity \eqref{eq:valpha}, i.e.\ through the $\mathcal J$-even
charge $H_-$.  The generator $Q_{\bar\alpha}$ is Hermitian in the naive
sense and enters as $\delta\mathcal O=\lambda[Q_{\bar\alpha},\mathcal O]$
without a factor of $i$, so the transformation it generates is not unitary:
$\epsilon(z)$ has real coefficients on the plane and on the Lorentzian
cylinder it is a shift of Euclidean time rather than a rotation, as
expected for a response to an imaginary energy-density profile.

\item[(iii)] This is the state-dependent dynamical coordinate
transformation of \cite{Cardy:2019qao,Hirano:2020ppu},
$z\to z+\frac{\delta\mu}{\pi}\int\bar T$, with $\bar T$ replaced by its
expectation value in the state: the modes $p\neq0$ of $\bar T$ give the
part of $\xi$ that depends on $\sigma+t$ and its zero mode gives the
velocity. In the vacuum $\langle\bar L_{p\neq0}\rangle=0$
and only the velocity changes, a finite-size effect that disappears on
the plane, which is why two-point functions of holomorphic fields have
no $O(\lambda)$ correction there.  In the naive norm the same formula
holds with
$\langle\bar L_{\mp2m}\rangle=-\frac m2\sinh2\bar\alpha_m$ for both signs, i.e.\
$\epsilon(z)=\frac{\pi}{4L^2}\sum_{m>0}\sinh2\bar\alpha_m\,(z^{1-2m}-z^{2m+1})$,
and to first order the antipodal singularity of the naive-norm correlator at
$zw=1$ \cite{Ryu:2022ffg} is displaced to
$(z+\lambda\epsilon(z))(w+\lambda\epsilon(w))=1$. For constant $\bar\alpha$,
where this singularity arises, $\epsilon(z)$ continues to
$-\frac{\pi\sinh2\bar\alpha}{2L^2}\frac{z^2}{1-z^2}$ and is itself singular at
$z=\pm1$, so the statement is formal there.

\item[(iv)] For constant $\bar\alpha_n=\bar\alpha$ the sum in $\epsilon$ runs over odd $p=2m$ and is formally
$\sum_m(z^{2m+1}+z^{1-2m})\to \frac{z^2}{1-z^2}+\frac{z^2}{z^2-1}=0$
under the continuation used in \cite{Ryu:2022ffg}.  Within that continuation
constant $\alpha$'s give no $O(\lambda)$ correction at $t=0$, and genuine
effects need $n$-dependent, normalizable $\alpha_n$.
\item[(v)] At $O(\lambda^2)$ the replacement $\bar L_p\to\langle\bar L_p\rangle$
fails where the correction involves the connected
$\langle\!\langle\bar L_p\bar L_q\rangle\!\rangle_{\bar\alpha}$, i.e.\ the
fluctuations of the squeezing together with the $O(\lambda)$ correction to
$\mathcal J_\lambda$ in the bra.  This is the correlator counterpart of the
variance term in \eqref{eq:Ealpha}.
\end{itemize}

The $T\bar T$ deformation and the $\alpha$-vacua are two non-$\mathcal J$-unitary
similarity transformations of the same Fock space, each compensated by a
new metric ($\mathcal J_\lambda$ and the $\tilde{\mathcal J}$ of
\cite{Ryu:2022ffg}).  They do not commute, $[\mathcal G_\alpha,G]\neq0$, but
the natural composition \eqref{eq:alphadef} preserves every kinematic
property of the $\alpha$-vacua including the exact global $sl(2,\mathbb R)$.
What the deformation changes is dynamical: the states are no longer
closed under time evolution, their energy departs from the universal
flow at $O(\lambda^2)$ by a specific-heat term, the non-chiral ones are
unstable for $\lambda<0$,  and their local correlators are corrected at
$O(\lambda)$ by a conformal reparametrization whose profile is set by the
pair correlations $\tanh2\bar\alpha_m$ of the opposite chirality.  Which
of these statements survive the sum over all orders, and whether an
all-orders deformed $\alpha$-vacuum can be characterized intrinsically
(for instance as the state annihilated by a $\lambda$-dependent
Bogoliubov rotation of the local fields), we leave open.

\section{Summary and discussion}
\label{sec:summary}

We have constructed the $T\bar T$ deformation of the free symplectic
fermion and followed three of its structures through the deformation, namely
the $\mathcal J$-inner product that makes the seed unitary, the $c$-functions
and the $\alpha$-vacua. One fact controls the construction. The deforming
operator $\dot{\bar\psi}\dot\psi\,\bar\psi'\psi'$ is the top form in the four
Grassmann derivatives. The action \eqref{eq:action} is therefore the exact
solution of the flow equation $\partial_{\lambda_s}\mathcal L=\det T_{\mu\nu}$
with $\lambda_s=\lambda/4$, the trace relation
$\eta^{\mu\nu}T_{\mu\nu}=-8\lambda\,\cT\bar\cT$ holds as an exact phase-space
identity, the Hamiltonian truncates at quartic order and the brackets are
undeformed. The Burgers equation for the energies follows from the
Hellmann-Feynman theorem and factorization, and the spectrum is the universal
one with $c_{\rm eff}=1$ in the vacuum energy. The negativity of $c$ never
enters the spectrum, whose critical couplings follow the pattern of a unitary
$c=1$ seed. The non-unitarity of the seed enters instead through the inner
product. The canonical map to the energy frame is generated by
$G\propto\sum_{p\neq0}\frac1pL_p\bar L_p$, which is Hermitian but not
$\mathcal J$-Hermitian, so the map is an ordinary unitary conjugation that is
not $\mathcal J$-unitary. In the local frame the deformed Hamiltonian is then
Hermitian with respect to $\mathcal J_\lambda=U^\dagger\mathcal JU$. This is
the mechanism of the $\alpha$-vacua of \cite{Ryu:2022ffg}, a similarity
transformation compensated by a new metric, and its consequence for the rest
of the paper is that local operators are $\mathcal J_\lambda$- rather than
$\mathcal J$-Hermitian.

The three $c$-functions separate what the deformation does to the
spectrum from what it does to local operators. The finite-size scaling
function $c(L)=2/(1+\sqrt{1-x})$ with $x=\pi\lambda/6L^2$ sees only the
spectrum. It is exact and monotonic, decreasing along the flow for
$\lambda>0$ until it ends at a branch point with the value $2c_{\rm eff}$, and
increasing for $\lambda<0$, where the spectrum is complex at high energies.
Zamolodchikov's function $C(r)$ sees the local stress tensor but not the inner
product. Through third order it depends on the seed only through $c^2$, with a
logarithm in \eqref{eq:cZam3} that agrees with the first-order four-point
function of \cite{Hirano:2020ppu}, so it cannot tell the symplectic fermion
from a $c=2$ theory before fourth order. The hashed function of
\cite{Castro-Alvaredo:2017udm} sees the inner product, and it is where the
non-unitarity of the seed becomes visible. In the $\mathcal J$-Hilbert space
the central term of $\langle TT\rangle$ sits entirely in the $\mathcal J$-odd
part of the stress tensor, whose anti-Hermiticity is what requires $c\leq0$.
The $\mathcal J$-even part has a vanishing connected two-point function in any
Fock vacuum and, at finite temperature, a temperature-dependent double pole
but no fourth-order pole. The hashed function is therefore non-negative and
monotonic, as the $c_{\rm eff}$-theorem requires, but its fixed-point value is
$0$, or $|c|$ for the alternative choice $\langle\tau^\#\tau\rangle$, rather
than $c_{\rm eff}$. The integrated thermal identity behind the theorem holds
and is carried by the $\mathcal J$-even part. What fails is the step from that
identity to the plane two-point function, because the $\mathcal J$-even part
of the stress tensor is non-local.

The $\alpha$-vacua show the same split between kinematics and dynamics.
Defined as Bogoliubov rotations of the dressed oscillators, the deformed
$\alpha$-vacua keep every property of the undeformed ones that does not
involve the Hamiltonian, including an exact global $sl(2,\mathbb R)$. We
identified it with the $Sp(2)$ symmetry of the action, and it commutes with
the full Virasoro algebra. Under time evolution the states leave the
Bogoliubov family. Their energy departs from the universal flow at second
order by a term proportional to the specific heat of the seed, the non-chiral
ones are unstable for $\lambda<0$, and their local correlators are corrected
at first order by the conformal reparametrization \eqref{eq:confshift}, whose
profile is set by the pair correlations $\tanh2\bar\alpha_m$ of the opposite
chirality. Constant $\alpha$'s give no first-order correction at $t=0$.

Three parts of the construction remain to be completed. The canonical map
is known to first order. The all-orders map, with its double-dressed generator
and $L_0,\bar L_0$ counterterms, should remain an ordinary unitary conjugation
if the truncation of the Hamiltonian persists, and this needs to be checked.
The periodic sector, where the seed is the logarithmic theory with the $h=0$
Jordan block and the critical coupling is negative, has not been treated. The
first-order map leaves its zero modes untouched, and the fate of the Jordan
block under $T\bar T$ is open. On the $c$-functions, the
scheme-dependent scale $\ell$ in the third-order logarithm can be fixed by a
Feynman-diagram computation with the single quartic vertex, and the relation
between the hashed stress tensor of \cite{Castro-Alvaredo:2017udm} and
Virasoro data that would give $c_{\rm eff}$ at the fixed point is still
missing.

Two further questions concern positivity and de Sitter space. The
positivity of $\langle\hat\Theta\hat\Theta\rangle$ at second order is an
accident of leading order and is expected to fail at distances of order
$\sqrt{|\lambda|}$ \cite{Hirano:2020ppu,Haruna:2020wjw}. In the large-$N$
analysis of \cite{Haruna:2020wjw} the coefficient of the induced Liouville
action responsible for the negative-norm bound states is proportional to $-c$.
It changes sign for the symplectic fermion, which raises the question whether
$N$ copies of the deformed model are free of such states. On the
$\alpha$-vacua, $T\bar T$ displaces the antipodal singularity of the
naive-norm correlator at $zw=1$ by a state-dependent reparametrization at
first order. The three-dimensional symplectic fermion is the proposed dual of
higher-spin de Sitter gravity \cite{Anninos:2011ui}, and the de Sitter analogy
motivated \cite{Ryu:2022ffg}. A $T\bar T$-like deformation of that model may
displace the antipodal singularity of the bulk $\alpha$-vacua in the same
way.

\section*{Acknowledgments}
K.L. was supported by a KIAS Individual Grant (PG096201) at Korea Institute for Advanced Study. J.Y. was supported by the National Research Foundation of Korea (NRF) grant funded by the Korean government (MSIT) (RS-2022-NR069038). J.Y. and H.P. were supported by Brain Pool program funded by the Ministry of Science and ICT through the National Research Foundation of Korea (RS-2025-25457100).

\bibliographystyle{JHEP}

\bibliography{ttbar} 
  
\end{document}